\pdfoutput=1
\documentclass[twocolumn]{aastex631}
\makeatletter
\long\def\frontmatter@title@above{\vspace*{-\headsep}\vspace*{\headheight}\par\vspace*{-\baselineskip}\vspace*{0.625in}}
\makeatother
\usepackage{amsmath}
\newcommand{\Pd}{3584}
\newcommand{\PdUp}{64}
\newcommand{\PdLo}{63}
\newcommand{\ecc}{0.522}
\newcommand{\eccErr}{0.004}
\newcommand{\inc}{122.6}
\newcommand{\incErr}{0.2}
\newcommand{\Kone}{11.11}
\newcommand{\KoneErr}{0.21}
\newcommand{\plx}{12.952}
\newcommand{\dist}{77.2}

\newcommand{\fMraw}{0.5471}
\newcommand{\fM}{0.540}
\newcommand{\fMerr}{0.009}
\newcommand{\fMerrPct}{1.7}
\newcommand{\fsysPct}{1.6}
\newcommand{\lastPeri}{2025.67}
\newcommand{\nextPeri}{2035.46}
\newcommand{\rvMarch}{-9.4}
\newcommand{\rvApril}{-10.2}
\newcommand{\rvWinErr}{1.0}
\newcommand{\PsigPrior}{70}
\newcommand{\PsigOneRV}{22}

\newcommand{\MoneS}{0.885}
\newcommand{\MoneSerr}{0.044}
\newcommand{\MoneH}{0.823}
\newcommand{\MoneHerr}{0.052}
\newcommand{\MtwoS}{1.42}
\newcommand{\MtwoSLo}{1.39}
\newcommand{\MtwoSHi}{1.46}

\newcommand{\PgtWDS}{0.88}

\newcommand{\MtwoH}{1.38}
\newcommand{\MtwoHLo}{1.34}
\newcommand{\MtwoHHi}{1.42}

\newcommand{\PgtWDH}{0.46}

\newcommand{\Mtwo}{1.40}
\newcommand{\MtwoLo}{1.36}
\newcommand{\MtwoHi}{1.44}
\newcommand{\MtwoLoNF}{1.31}
\newcommand{\MtwoHiNF}{1.48}
\newcommand{\PgtWD}{0.67}
\newcommand{\PgtONe}{0.77}

\newcommand{\dMdM}{0.71}
\newcommand{\bndStwo}{1.354}
\newcommand{\bndSthree}{1.319}
\newcommand{\bndHtwo}{1.297}
\newcommand{\bndHthree}{1.256}
\newcommand{\MoneNeedOpt}{0.91}
\newcommand{\MoneNeed}{0.95}
\newcommand{\PNS}{0.48}
\newcommand{\PNSlo}{0.25}
\newcommand{\PNShi}{0.85}
\newcommand{\PNSS}{0.67}
\newcommand{\PNSH}{0.39}
\newcommand{\PNSSH}{0.52}

\newcommand{\PNSone}{0.54}
\newcommand{\PNSoneLo}{0.30}
\newcommand{\PNSoneHi}{0.87}
\newcommand{\PNSfwwA}{0.44}
\newcommand{\PNSfwwALo}{0.22}
\newcommand{\PNSfwwAHi}{0.78}
\newcommand{\PNSfwwB}{0.35}
\newcommand{\PNSfwwBLo}{0.17}
\newcommand{\PNSfwwBHi}{0.62}
\newcommand{\PNSbfe}{0.34}
\newcommand{\PNSbfeLo}{0.16}
\newcommand{\PNSbfeHi}{0.77}
\newcommand{\PNSfwmZero}{0.49}
\newcommand{\PNSfwmZeroLo}{0.26}
\newcommand{\PNSfwmZeroHi}{0.87}
\newcommand{\PNSfwmA}{0.45}
\newcommand{\PNSfwmALo}{0.23}
\newcommand{\PNSfwmAHi}{0.82}
\newcommand{\PNSfwmB}{0.39}
\newcommand{\PNSfwmBLo}{0.19}
\newcommand{\PNSfwmBHi}{0.73}
\newcommand{\PNSpairs}{0.30}
\newcommand{\PNSpairsLo}{0.14}
\newcommand{\PNSpairsHi}{0.56}
\newcommand{\PNSnoZP}{0.52}
\newcommand{\PNSnoZPLo}{0.32}
\newcommand{\PNSnoZPHi}{0.87}

\newcommand{\injWhite}{0.76}
\newcommand{\injFormal}{0.77}
\newcommand{\injK}{0.9}
\newcommand{\injV}{1.3}
\newcommand{\injN}{300}
\newcommand{\boundsRows}{0.81 & 1.369 & 1.310 & 1.282 & 1.261 \\
0.84 & 1.390 & 1.331 & 1.304 & 1.284 \\
0.86 & 1.404 & 1.345 & 1.319 & 1.299 \\
0.88 & 1.418 & 1.359 & 1.333 & 1.313 \\
0.90 & 1.432 & 1.373 & 1.348 & 1.328 \\
0.92 & 1.446 & 1.387 & 1.362 & 1.343 \\
0.94 & 1.460 & 1.401 & 1.376 & 1.357 \\}
\newcommand{\PNScurveCa}{0.30}
\newcommand{\PNScurveCb}{0.50}

\newcommand{\PNScurveCd}{0.82}

\newcommand{\PNScurveCf}{0.88}
\newcommand{\MoneNeedONe}{0.93}
\newcommand{\MoneNeedOptONe}{0.89}

\newcommand{\PNSpmin}{0.35}
\newcommand{\PNSpminLo}{0.01}
\newcommand{\PNSpminHi}{0.91}
\newcommand{\PNStayar}{0.46}
\newcommand{\npmin}{192}
\newcommand{\nfit}{402}
\newcommand{\PNSallLo}{0.30}

\newcommand{\injThr}{137}
\newcommand{\injKeptK}{338}
\newcommand{\injKeptV}{307}
\newcommand{\injNsys}{2300}
\newcommand{\bndSthreeNoSys}{1.326}
\newcommand{\bndHthreeNoSys}{1.261}
\newcommand{\fMstatPct}{0.78}
\newcommand{\fMstatOneRV}{0.42}
\newcommand{\bndOneStat}{1.392}
\newcommand{\bndOneFloor}{1.355}

\newcommand{\distZP}{76.9}
\newcommand{\PNSthree}{0.54}
\newcommand{\PNSthreeLo}{0.37}
\newcommand{\PNSthreeHi}{0.87}
\newcommand{\MtwoThree}{1.42}
\newcommand{\PgtWDThree}{0.78}

\newcommand{\shelfFrac}{10}
\newcommand{\nextPeriErr}{0.39}
\newcommand{\lastPeriErr}{0.20}
\newcommand{\PNSjointLo}{0.16}
\newcommand{\PNSjointHi}{0.88}

\newcommand{\PdSys}{127}
\newcommand{\PdTot}{144}
\newcommand{\nextPeriTot}{0.8}
\newcommand{\rvWinTot}{2.1}
\newcommand{\fsysOneRV}{1.2}
\newcommand{\fTotOneRV}{1.2}
\newcommand{\corrVisit}{0.90}
\newcommand{\PNScs}{0.79}

\newcommand{\PNScsNodeLo}{0.71}
\newcommand{\PNScsNodeHi}{0.92}
\newcommand{\PNScsRow}{0.71}
\newcommand{\PNScsMone}{0.88}
\newcommand{\censusMone}{0.94}
\newcommand{\censusMtwo}{1.47}
\newcommand{\betaTwo}{2.1}
\newcommand{\betaThree}{3.2}
\newcommand{\kappaZP}{1.004}
\newcommand{\kappaZPerr}{0.020}
\newcommand{\cmdN}{1378}
\newcommand{\cmdBluer}{99.4}
\newcommand{\cmdBluerNoExt}{99.6}
\newcommand{\cmdMedian}{0.91}
\newcommand{\cmdColour}{0.745}
\newcommand{\spanYr}{5.1}
\newcommand{\covFrac}{0.52}
\newcommand{\PNSfeh}{0.89}
\newcommand{\PNSvetEq}{0.47}
\newcommand{\PNSvetCs}{0.79}
\newcommand{\PNSvetAllEq}{0.44}
\newcommand{\PNSvetAllCs}{0.75}
\newcommand{\placeMin}{0.39}
\newcommand{\placeMax}{1.07}
\newcommand{\cmdNnoext}{1341}
\newcommand{\rowFortyEightMone}{1.36}
\newcommand{\rowFortyEightMoneLo}{1.27}
\newcommand{\rowFortyEightMoneHi}{1.46}
\newcommand{\rowFortyEightMtwo}{1.24}
\newcommand{\rowFortyEightMtwoLo}{1.20}
\newcommand{\rowFortyEightMtwoHi}{1.28}
\newcommand{\csMtwo}{1.46}

\newcommand{\PNSmpHi}{0.54}
\newcommand{\PNSpminCs}{0.73}
\newcommand{\PNSpminCsLo}{0.13}
\newcommand{\PNSpminCsHi}{0.93}
\newcommand{\anchorFailPct}{36}
\newcommand{\PNSscaleCs}{0.71}
\newcommand{\PNSscaleEq}{0.37}
\newcommand{\PNSrA}{0.44}
\newcommand{\PNSrALo}{0.19}
\newcommand{\PNSrAHi}{0.79}

\newcommand{\PNSrACs}{0.69}

\newcommand{\PNSrB}{0.19}
\newcommand{\PNSrBLo}{0.00}
\newcommand{\PNSrBHi}{0.62}
\newcommand{\PNSrBH}{0.14}
\newcommand{\PNSrBCs}{0.30}

\newcommand{\PNSrC}{0.07}
\newcommand{\PNSrCLo}{0.00}
\newcommand{\PNSrCHi}{0.45}

\newcommand{\PNSrCCs}{0.09}

\newcommand{\PNSrD}{0.00}
\newcommand{\PNSrDLo}{0.00}
\newcommand{\PNSrDHi}{0.20}

\newcommand{\PNSrDCs}{0.00}

\newcommand{\nodesFid}{18}
\newcommand{\dlnLnullFid}{14.1}
\newcommand{\dlnLnullFree}{0.4}
\newcommand{\rNullBest}{0.25}
\newcommand{\rAltBest}{0.15}
\newcommand{\nWDlow}{707}
\newcommand{\nWDhigh}{378}

\newcommand{\rFidPctAll}{0.35}
\newcommand{\rBPctAll}{3.5}
\newcommand{\rCPctAll}{5.2}
\newcommand{\rDPctAll}{8.7}
\newcommand{\nIPDfail}{169}
\newcommand{\nIPDanchorFail}{20}
\newcommand{\nIPDkeep}{233}
\newcommand{\PNSipd}{0.53}
\newcommand{\PNSipdCs}{0.81}

\newcommand{\nTrPfourteen}{95}
\newcommand{\fPfourteenPct}{-0.60}
\newcommand{\PdPfourteen}{3545}
\newcommand{\PdDarkSixteen}{3596}
\newcommand{\chiPfourteenCost}{7.9}
\newcommand{\MtwoPfH}{1.37}
\newcommand{\PgtWDPfH}{0.41}
\newcommand{\MtwoPf}{1.40}
\newcommand{\PgtWDPf}{0.63}
\newcommand{\wSmin}{10}
\newcommand{\wSminPf}{20}
\newcommand{\hdTFchiDark}{3804}
\newcommand{\hdTFchiCat}{3641}
\newcommand{\hdTFdofCat}{27}
\newcommand{\hdTFchiFree}{2758}
\newcommand{\hdTFdofFree}{25}
\newcommand{\hdTFn}{31}
\newcommand{\hdTFpp}{32.6}
\newcommand{\hdTFjump}{10.7}
\newcommand{\hdTFjumpDt}{28}
\newcommand{\hdTFjumpMax}{1.3}
\newcommand{\nCloseMain}{17935}
\newcommand{\nCloseSupp}{728}

\newcommand{\nCloseSig}{362}
\newcommand{\nCloseFive}{1407}
\newcommand{\nCloseFiveCen}{534}
\newcommand{\ftN}{19}
\newcommand{\ftMH}{-0.60}
\newcommand{\ftMHlo}{-1.31}
\newcommand{\ftMHhi}{-0.45}
\newcommand{\ftTeff}{5613}

\newcommand{\ftSig}{3.3}
\newcommand{\ftNfield}{1503}
\newcommand{\ftNns}{1019}
\newcommand{\ftNnsBluer}{1}
\newcommand{\ftHostMH}{-0.19}
\newcommand{\rvOnlyP}{4800}
\newcommand{\rvOnlyLo}{3800}
\newcommand{\rvOnlyHi}{8300}
\newcommand{\rvOnlyDchi}{1.6}
\newcommand{\stepMas}{+0.010}
\newcommand{\stepErr}{0.015}

\newcommand{\MtwoSB}{1.43}
\newcommand{\MtwoSBerr}{0.04}
\newcommand{\PgtWDSB}{0.91}
\newcommand{\PgtThirtySevenSB}{0.95}

\newcommand{\heVosc}{17}
\newcommand{\heSeisMassPct}{4}
\newcommand{\apRotSapLo}{153}
\newcommand{\apRotSapHi}{395}
\newcommand{\apRotShortHi}{167}
\newcommand{\hmBetaPhys}{2.5}
\newcommand{\hmKapFive}{3.2}
\newcommand{\hmKapSix}{2.5}
\newcommand{\hmWtwoFive}{5.3}
\newcommand{\hmWtwoSix}{4.4}
\newcommand{\hmWtwoSeven}{3.6}
\newcommand{\hmRoomAin}{0.62}
\newcommand{\hmRoomPin}{150}
\newcommand{\hmMdMaxKappa}{0.44}
\newcommand{\hmMdMaxWtwo}{0.46}
\newcommand{\hmKsFracTwo}{3}
\newcommand{\hmKsFracThree}{5}
\newcommand{\hmKsFracFour}{11}
\newcommand{\hmDKTwo}{3.9}
\newcommand{\hmDKThree}{3.1}
\newcommand{\hmDKFour}{2.3}
\newcommand{\hmPairGAgeMyr}{9}
\newcommand{\hmPairFUVAgeH}{1.1}
\newcommand{\hmPairFUVAgeHe}{1.8}
\newcommand{\hmGWhours}{6}
\newcommand{\hmWobPeri}{17}
\newcommand{\hmWobPinOne}{45}
\newcommand{\hmWobAst}{1.5}
\newcommand{\covN}{1000}
\newcommand{\covFformalSixtyEight}{70}
\newcommand{\covFformalNinetyFive}{96}
\newcommand{\covFpaperSixtyEight}{98.5}
\newcommand{\covFpaperNinetyFive}{100}
\newcommand{\covMtwoMixSixtyEight}{73}
\newcommand{\covMtwoMixNinetyFive}{97}
\newcommand{\covPsd}{0.07}
\newcommand{\covRelMaxDev}{0.05}
\newcommand{\covBoneBiasMax}{0.12}
\newcommand{\covKallNinetyFive}{84}
\newcommand{\covWobAmp}{0.08}
\newcommand{\covWobScat}{1.1}
\newcommand{\covAccAdd}{1.5}
\newcommand{\covFalseConfHe}{52}
\newcommand{\epXexp}{85}
\newcommand{\epXcounts}{0}
\newcommand{\epXbkg}{1.1}
\newcommand{\epXlum}{6.8\times10^{28}}
\newcommand{\epNsTone}{2.5}
\newcommand{\epAccLo}{8.7\times10^{25}}
\newcommand{\epAccHi}{8.7\times10^{26}}
\newcommand{\epRacsMid}{0.46}
\newcommand{\epRacsMidRms}{0.15}
\newcommand{\epAtnfN}{3052}
\newcommand{\epAtnfFracMid}{99.6}
\newcommand{\epGamRatio}{28}
\newcommand{\epU}{-25}
\newcommand{\epV}{-10}
\newcommand{\epW}{-32}
\newcommand{\epKickMax}{82}
\newcommand{\epVsysMax}{64}
\newcommand{\epBlaauwVsys}{4}
\newcommand{\nelDA}{42.9}
\newcommand{\nelSigA}{8.0}
\newcommand{\nelPA}{8.4}
\newcommand{\nelDB}{55.2}
\newcommand{\nelSigB}{4.0}
\newcommand{\nelDC}{72.6}
\newcommand{\nelSigC}{3.7}
\newcommand{\nelFlo}{0.35}
\newcommand{\nelFhi}{0.38}
\newcommand{\nelMtwoLo}{0.94}
\newcommand{\nelMtwoHi}{0.99}
\newcommand{\nelMoneNeedLo}{1.01}
\newcommand{\nelMoneNeedHi}{1.12}
\newcommand{\nelMtwoHeavyLo}{1.18}
\newcommand{\nelMtwoHeavyHi}{1.25}
\newcommand{\nelMoneNeedWDLo}{1.24}
\newcommand{\nelMoneNeedWDHi}{1.37}
\newcommand{\nEvClose}{18}
\newcommand{\evD}{75.1}
\newcommand{\evP}{557}
\newcommand{\evSig}{117}
\newcommand{\evF}{0.34}
\newcommand{\evMG}{-0.1}
\newcommand{\evMtwoLo}{1.42}
\newcommand{\evMtwoHi}{1.86}
\newcommand{\wdhPA}{0.42}
\newcommand{\wdhPB}{0.21}
\newcommand{\wdhPC}{0.38}
\newcommand{\PNSlwMix}{0.24}
\newcommand{\PNSlwS}{0.33}
\newcommand{\PNSlwH}{0.19}
\newcommand{\PNSlwCs}{0.38}
\newcommand{\dnuNormal}{180}
\newcommand{\dnuTen}{161}

\shorttitle{The nearest neutron-star candidate orbiting a Sun-like star}
\shortauthors{Mathur}
\newcommand{\msun}{M_\odot}
\newcommand{\kms}{\mathrm{km\,s^{-1}}}
\newcommand{\gaia}{\textit{Gaia}}

\begin{document}

\title{HD 165353: The Nearest Known Neutron-Star Candidate\\ Orbiting a Sun-like Star, 250 Light-Years Away}

\author{Varun Mathur}
\affiliation{Independent researcher; \url{https://x.com/varun_mathur}}
\begin{abstract}
\gaia\ DR4 shows that the Sun-like G dwarf HD\,165353, 77\,pc (250 light-years) away, has an unseen companion of $M_2=\Mtwo\,[\MtwoLo,\MtwoHi]\,\msun$ (68\%) on a 9.8-yr orbit. This mass matches the DR4 catalogue value and straddles the maximum white-dwarf (WD) mass of 1.37--1.38\,$\msun$, with $P(M_2>1.382)=\PgtWD$.
The radial-velocity and astrometric orbits agree to 2\%. A line-free companion therefore emits $<\betaTwo$\% of the $G$-band light at $2\sigma$, and the light budget rules out one, two or three main-sequence stars of this mass.
HD\,165353 thus hosts the nearest known neutron-star (NS) candidate orbiting a Sun-like star: it is the nearest companion that the light budget shows cannot be ordinary stars and whose median mass exceeds the WD maximum. Of the closer published candidates, only the companion of the giant $\pi$\,Scl (68\,pc) was proposed with a mass above the WD maximum, and archival VLTI data show that it is luminous, with the infrared flux of a close pair of K dwarfs \citep{Mathur2026piscl}.
The companion is an NS, an ultramassive WD, or an inner pair of WDs or of a WD and an M dwarf. Which one depends on the host mass and on how common inner WD pairs are. The host mass hinges on the star's unmeasured metallicity and helium content. A census-based prior gives $P$(NS)$=\PNS$ if inner WD pairs are rare, and \PNSrD--\PNSjointHi\ over the prior variants, host-mass weightings and inner-pair rates we test with isochrone host masses. A high-resolution spectrum of the host and one radial velocity in 2027 are the next tests, but no current datum excludes an inner WD pair.
Our analysis was first made public on 2026 December 11 \citep{Mathur2026zenodo}. For the host mass adopted in a later analysis by \citet{Shariat2026}, since temporarily withdrawn, our mass function gives the same $M_2$ that they report.
\end{abstract}


\begin{figure}[b!]
\centering\includegraphics[width=0.44\textwidth]{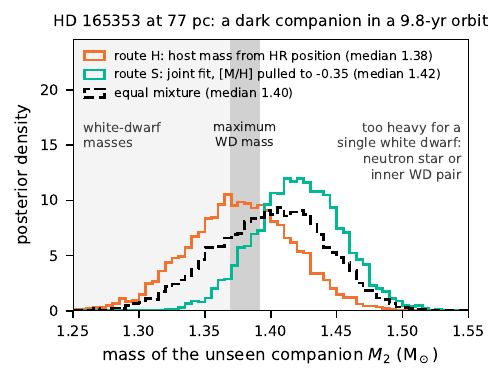}
\caption{The key result. Posterior mass of the unseen companion of HD\,165353 for each host-mass route (route S, ``joint fit'': spectroscopic inputs fitted jointly with the luminosity, which pulls [M/H] to $-0.35$, $M_1=\MoneS\pm\MoneSerr$; route H, HR position only, $M_1=\MoneH\pm\MoneHerr$) and their equal mixture, from the DR4 orbit with the parallax zero point applied and the \fsysPct\% systematic. The dark grey strip marks the maximum white-dwarf mass (1.369--1.382\,$\msun$, extended by 0.01 for illustration only, which enters no number; $P(M_2>1.392)=0.59$ for the equal mixture; rigid rotation can raise the limit to $\approx1.47\,\msun$, \citealt{Boshkayev2013}, but only for rotation near break-up). To its right the companion is too heavy for a single white dwarf: it is an NS, or an inner pair of a white dwarf with a white dwarf or an M dwarf (\S\ref{sec:remain}). Section~\ref{sec:mass} and Fig.~\ref{fig:masses} give the full derivation.\label{fig:key}}
\end{figure}

\section{Introduction}\label{sec:intro}
Astrometric orbits from \gaia\ \citep{GaiaMission} reveal dormant compact objects, stars whose photocentre traces a Keplerian orbit around a companion
too massive to be a luminous star of the observed light. This method has found three dormant black holes \citep{ElBadry2023BH1,ElBadry2023BH2,Panuzzo2024BH3}
and a population of candidate neutron stars (NSs) in wide orbits around main-sequence (MS) stars \citep{ElBadry2024NS1,ElBadry2024NS}.
Related DR3 searches include \citet{Shahaf2023,Shahaf2024} and \citet{Andrews2022}. These NSs never accreted from their companions, and their wide orbits are hard to produce with standard binary-evolution models.

Companions of 1.2--1.5\,$\msun$ overlap the most massive white dwarfs (WDs), and in \gaia\ astrometric binaries the observed WD mass function appears to fall off steeply above $\sim$1.2\,$\msun$ \citep{Hallakoun2024}.
NSs lighter than 1.3\,$\msun$ exist \citep{Ozel2016}, and the lightest precisely measured has $1.174\pm0.004\,\msun$ \citep{Martinez2015}. Mass alone therefore identifies an NS only above the maximum WD mass. For non-rotating ultramassive WDs in general relativity, that maximum is $\simeq1.369\,\msun$ for O/Ne cores \citep{Althaus2022} and $\simeq1.382\,\msun$ for C/O cores \citep{Althaus2023}. The most massive WDs known come close to it \citep{Caiazzo2021}. A spectroscopic survey of \gaia\ WD candidates above 1.3\,$\msun$ finds none above 1.33--1.35\,$\msun$ and finds about half of them to be merger products \citep{Jewett2026}.
The astrometric mass function constrains $M_2$ only jointly with the host mass $M_1$, so the host mass is often the limiting quantity.

\begin{sloppypar}
HD\,165353 (CD$-$48\,12294; \gaia\ DR4 source 6706374111666408960) is a G dwarf at \dist\,pc. Its companion is the nearest known NS candidate (\S\ref{sec:nearest}). The only closer published candidate of comparable mass, $\pi$\,Scl, has a luminous companion that archival VLTI data fit as a close pair of K dwarfs \citep{Mathur2026piscl}. The companion mass, 1.39\,$\msun$, was already public in the DPAC DR4 \texttt{nss\_masses} table, and the star is the nearest row of the DR4 dark-companion table of \citet{Russell2026}. The GAMS triage catalogue of \citet{Shahaf2026} lists it as class III (dark), without individual discussion. It was flagged as a nearby NS finalist in a public vetting archive and set aside as already catalogued \citep{Pinho2026}.
Our analysis was first made public as a Zenodo record \citep[created 2026 December 11, 07:54 UTC;][]{Mathur2026zenodo}. \citet{Shariat2026}, submitted to arXiv on 2026 December 12 and temporarily withdrawn on 2026 December 15, report the same dark companion after our first report. Section~\ref{sec:shariat} compares the main results, and we use none of the new spectroscopic data that \citet{Shariat2026} report.

In this paper we determine the orbit from raw epoch data (\S\ref{sec:orbit}) and examine the host and an unresolved tension in its parameters (\S\ref{sec:host}).
We then derive the companion mass (\S\ref{sec:mass}), show that the companion is dark (\S\ref{sec:dark}), and weigh NS against WD with all priors stated (\S\ref{sec:pns}).
Section~\ref{sec:context} states why it is the nearest and places it among known NS candidates and NSs, \S\ref{sec:predictions} lists the observations that would decide the question, and \S\ref{sec:priorart} sets out what was public before this work.
\end{sloppypar}

\section{Data}\label{sec:data}
\subsection{Gaia}
HD\,165353 lies at $\alpha$=18:08:08.9, $\delta=-$48:51:21 and has $G=9.54$ and $G_{\rm BP}-G_{\rm RP}=0.769$. It has a DR3 \texttt{AstroSpectroSB1} solution \citep{GaiaDR3,Arenou2023,Halbwachs2023} and a DR3 \texttt{binary\_masses} entry with $M_2=1.20\,[1.04,1.40]\,\msun$.
\gaia\ DR4 \citep{GaiaDR4,Arenou2026} gives an \texttt{AstroSpectroSB1} solution with significance 60 (Table~\ref{tab:orbit}), and the DR4 \texttt{nss\_masses} table gives $M_2=1.39\,[1.30,1.49]\,\msun$ for $M_1=0.85\,\msun$.
The DR4 RVS two-body solution ($P=3514\,$d, $e=0.518$) uses the astrometric elements and is not an independent period. A Keplerian fitted to the 34 RVS velocities alone has its best $P$ at $\approx$\rvOnlyP\,d, with $\Delta\chi^2<1$ over \rvOnlyLo--\rvOnlyHi\,d, and the period of 3514\,d lies at $\Delta\chi^2=\rvOnlyDchi$ (code/v17\_checks.py). Our refit parallax gives a distance of \dist\,pc, and the zero-point-corrected value used for all masses gives \distZP\,pc. The catalogue parallax used by our census gives 77.1\,pc, and we write 77\,pc where the difference does not matter.
We use the following DR4 data:
\begin{itemize}
\item the epoch astrometry \citep{Hernandez2026}: 88 transit-averaged along-scan (AL) abscissae from 97 transits. We keep the CCDs used by the astrometric solution (AGIS) and remove $5\sigma$ CCD outliers. No transit is flagged blended or multi-peak, and nine have no AGIS-used CCD (\S\ref{sec:inject});
\item the 34 RVS epoch velocities flagged valid (2014.7--2019.8; \citealt{Katz2023}). Of the 33 gaps between consecutive epochs, 13 are shorter than 1.5\,d;
\item the RVS mean spectrum (S/N$\approx$209 per pixel);
\item XP metallicities \citep{Andrae2023,Zhang2023};
\item the epoch $G$ photometry (96 epochs, rms 1.5\,mmag).
\end{itemize}
The DR2 and DR3 single-star solutions, with RUWE$_{\rm DR3}=48.5$, show proper-motion offsets in the sense the orbit predicts. Their formal offsets reach 8.5$\sigma$, but their transits are a subset of DR4's, so this check is not independent, but the Tycho-2 position at epoch 1991.7 is an independent check (\S\ref{sec:inject}).
We found no other public RV or high-resolution spectrum in the archives we searched up to 2026 December 11: ESO raw and Phase\,3, KOA, the HARPS RV bank, LAMOST, GALAH, APOGEE, RAVE, GCS and SB9.
The star is not in \textit{Hipparcos}.

\subsection{Photometry and multi-wavelength limits}
\begin{itemize}
\item SED: SkyMapper DR4 $u,v$ \citep{Onken2024}, Tycho-2 $B_T,V_T$, APASS $B,V$, \gaia\ $G, G_{\rm BP}, G_{\rm RP}$, 2MASS $JHK_s$ \citep{Skrutskie2006} and AllWISE W1--W2 \citep{Wright2010}.
\item SPHEREx: forced spectrophotometry at 3.8--5.0\,$\mu$m from 81 clean exposures \citep{Dore2014}. The shorter-wavelength detectors saturate on this star.
\item X-ray, radio and $\gamma$-ray limits: eRASS1 \citep{Merloni2024}, ROSAT, RACS \citep{Hale2021,Duchesne2023}, SUMSS, TGSS, GLEAM \citep{HurleyWalker2017}, \textit{Fermi}-LAT \citep{Abdollahi2020} and the ATNF catalogue \citep{Manchester2005,ATNF}.
\item TESS \citep{Ricker2015}: five sectors show only a 0.534\,d signal from an RR\,Lyrae star 35$''$ away.
\end{itemize}
There is no HST, JWST, \textit{Spitzer}, \textit{Chandra}, Swift or GALEX coverage of the star.

\section{The orbit}\label{sec:orbit}
\subsection{Joint fit of raw epoch astrometry and RVs}
\begin{figure*}
\centering\includegraphics[width=0.85\linewidth]{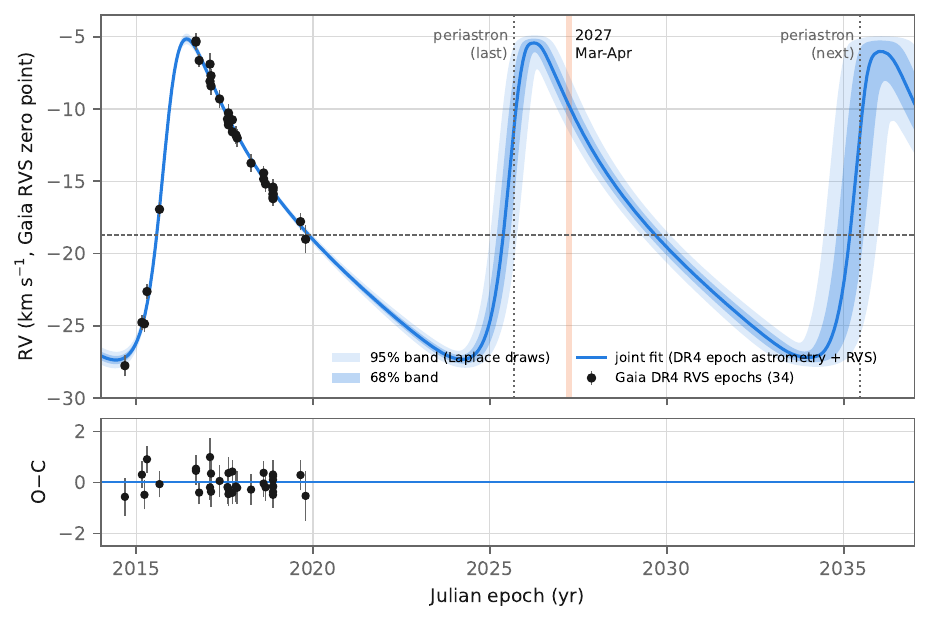}
\caption{\gaia\ DR4 RVS epoch velocities with the joint orbit and its 68/95\% prediction bands (Gaussian draws around the best fit). Dotted lines mark the last and next periastron.
The shaded strip marks 2027 March--April. The lower panel shows residuals. The bands are statistical only; with the injection systematics the next periastron is uncertain by $\pm\nextPeriTot$\,yr.\label{fig:rv}}
\end{figure*}

\begin{figure*}
\centering\includegraphics[width=0.85\linewidth]{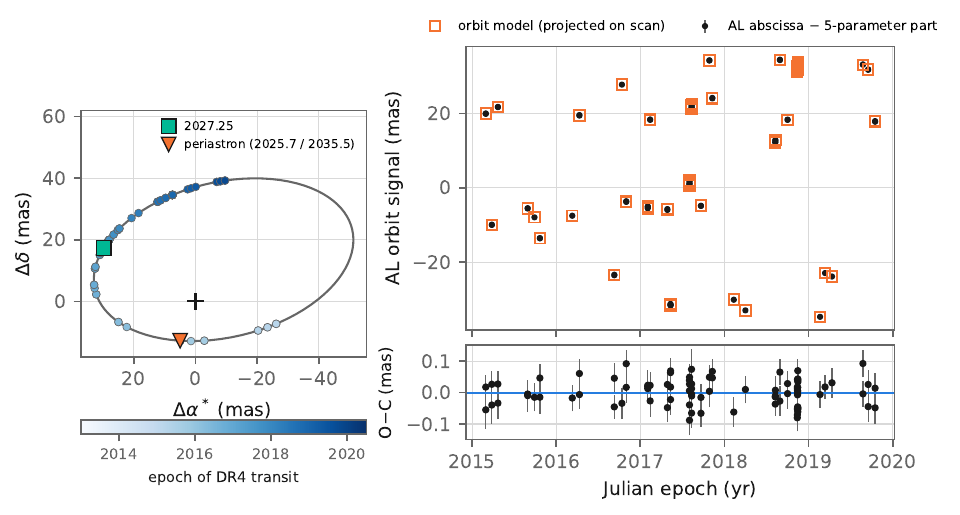}
\caption{Left: model photocentre positions at the DR4 transit epochs (east to the left). The square marks 2027.25 and the triangle marks periastron.
Right: along-scan orbit signal (abscissa minus the five-parameter motion) and the orbit model projected on each scan, with residuals below. Errors include the 1.35 scale factor.\label{fig:astro}}
\end{figure*}

We fit the AL abscissae and the RVs jointly with a single Keplerian. The model has 15 parameters:
\begin{itemize}
\item the five astrometric parameters;
\item $P$, $e$, $\omega$ and $T_{\rm p}$;
\item the photocentre Campbell elements $a_0$, $i$ and $\Omega$;
\item $\gamma$ and $K$;
\item an RV jitter capped at 1\,$\kms$, which converges to zero.
\end{itemize}
In the ``free'' model $K$ is independent of $a_0$, and in the ``dark'' model it is tied to the photocentre orbit.
We scale the astrometric uncertainties by 1.35 so that the astrometry-only fit has $\chi^2/\nu=1$.
The RV errors appear conservative, with $\chi^2_{\rm RV}=16.8$ for 34 epochs, and we do not rescale them.
The branch with $\omega_{\rm RV}=\omega_{\rm ast}$ is preferred over $\omega_{\rm ast}+180^\circ$ by $\Delta\chi^2=2822$, so the photocentre moves with the star that dominates the spectrum.
Table~\ref{tab:orbit} and Figs.~\ref{fig:rv} and \ref{fig:astro} show the result, which has $\chi^2=92.9$ for 88 transits and 34 RVs.

\begin{deluxetable*}{lcccc}
\tabletypesize{\scriptsize}
\tablecaption{Orbit of HD\,165353\label{tab:orbit}}
\tablehead{\colhead{Quantity} & \colhead{DR3 ASB1} & \colhead{DR4 ASB1 (catalogue)} & \colhead{This work} & \colhead{Source of our value}}
\startdata
$P$ (d)               & $3382\pm285$ & $3658\pm76$ & $\Pd^{+\PdUp}_{-\PdLo}\pm\PdSys$ & MCMC (stat; profile $\Delta\chi^2\le1$: 3511--3649); injection (sys) \\
$e$                   & $0.511\pm0.026$ & 0.525 & $\ecc\pm\eccErr$ & best fit; Laplace draws \\
$\omega$ (deg)        & $294.0\pm1.0$ & --- & $295.1\pm0.8$ & Laplace draws \\
$\Omega$ (deg)        & $96.8\pm0.7$ & --- & $97.0\pm0.1$ & Laplace draws \\
$i$ (deg)             & $122.7\pm0.3$ & $122.83\pm0.24$ & $\inc\pm\incErr$ & best fit; Laplace draws \\
$a_0$ (mas)           & $46.2\pm3.5$ & $49.35\pm0.82$ & $48.5\pm0.7$ & free-model MCMC (Laplace: $48.5\pm0.8$) \\
$\varpi$ (mas)        & $13.004\pm0.024$ & $12.969\pm0.014$ & $\plx\pm0.013$ & before zero-point correction \\
$K$ ($\kms$)          & --- & $11.09\pm0.35$ & $\Kone\pm\KoneErr$ & free-model best fit \\
$\gamma$ ($\kms$)     & $-18.1\pm0.3$ & --- & $-18.72\pm0.19$ & RVS zero point \\
last / next periastron (yr) & --- & late 2025 / --- & $\lastPeri\pm\lastPeriErr$ / $\nextPeri\pm\nextPeriErr$ & Laplace draws ($\pm\nextPeriTot$ incl.\ sys) \\
$f(M)$ ($\msun$), raw & --- & --- & $\fMraw^{+0.0038}_{-0.0036}$ & dark-model profile \\
$f(M)$ ($\msun$), adopted & --- & --- & $\fM\pm\fMerr$ & zero point $-0.055$\,mas; \fsysPct\% sys. \\
$\kappa=a_0/(\varpi\,a_{1,K})$ & --- & --- & $\kappaZP\pm\kappaZPerr$ & free-model MCMC, zero-point $\varpi$ (Laplace: $1.008\pm0.021$) \\
\enddata
\tablecomments{DR3 publishes Thiele--Innes constants; the DR3 $\omega$, $\Omega$ and $i$ are our conversion of them. Laplace draws are Gaussian draws around the re-polished best fit, which reproduces the MCMC $P$, $e$ and $K$ quantiles to 1\%. Raw $f(M)$ comes from the profile likelihood of the dark model, whose MCMC chain did not mix and was discarded; the free model gives 0.5462, 0.16\% lower; the other tabulated elements are free-model values. The free-model chain has no defined autocorrelation estimate and is not certified as converged; every MCMC value in this table is reproduced by the independent Laplace draws (within 0.4$\sigma$) and, for $P$, by the profile likelihood (\S\ref{sec:inject}).
In au, yr and $\msun$, $f(M)=a_1^3/P^2=M_2^3/(M_1+M_2)^2$ for a dark companion.}
\end{deluxetable*}

\subsection{Robustness and the mass-function error budget}\label{sec:inject}
The raw epochs pass all of our automated checks:
\begin{itemize}
\item our refit reproduces the DR4 catalogue orbit, with $|z|\le1.3$ in $P$, $e$, $a_0$ and $\varpi$. Both use the same transits, so this is a consistency check rather than an independent test. The 74-d difference in $P$, 3658 against 3584\,d, on identical data measures the pipeline dependence of the period. This difference is comparable to the statistical error of the period and supports the period systematic below;
\item no transit is a $>5\sigma$ outlier;
\item a step at the 2018 December refocus is not significant ($\stepMas\pm\stepErr$\,mas in the joint-fit residuals; only nine transits follow it);
\item free scan-angle harmonics ($k=2$--6) change $f(M)$ by $\le0.7\%$;
\item $\varpi/\sigma_\varpi=926$, passing the \citet{Halbwachs2023} cut.
\end{itemize}
The DR4 astrometric and RVS epochs together span 2014.7--2019.8, or \spanYr\,yr, and cover \covFrac\ of the orbit (the retained astrometry alone, 2015.16--2019.79, covers 0.47). The period is therefore the least constrained element, and the DR3 period lies 0.9$\sigma$ from DR4 with combined errors. Because the photocentre acceleration is well sampled, the mass function is much tighter than $P$.
Along the profile, $f(M)$ changes by 0.45\% per 1\% in $P$, and its $\Delta\chi^2=9$ points give $f(M)\ge0.536$ for the joint fit and $\ge0.531$ for the astrometry alone.

We estimate the systematic part of the error budget by injection--recovery. We simulate the best-fit orbit at the real 88 transit times, scan angles and parallax factors, and at the 34 RVS epochs, then refit.
\begin{itemize}
\item \emph{White noise only} (error scale 1.35; \injN\ realisations): $f(M)$ is unbiased, and its scatter, \injWhite\%, equals the formal error of \injFormal\%. The Laplace draws give \fMstatPct\% and the profile likelihood used for the bounds gives 0.70\%. No realisation falls outside its 3$\sigma$ interval (0.8 expected), consistent with nominal coverage.
\item \emph{Correlated systematics}, added on top of that already-inflated white noise (\injNsys\ realisations per mode). We keep only realisations whose refit $\chi^2$ is below the white-noise 97.7th percentile (\injThr; the real data give 92.9), which leaves \injKeptK\ and \injKeptV:
  \begin{itemize}
  \item random scan-angle harmonics ($k=2,4$; 0.1\,mas amplitude prior) add \injK\% to $f(M)$;
  \item per-visit attitude-like offsets (0.05\,mas) add \injV\%;
  \item neither biases $f(M)$ by more than 0.12\%.
  \end{itemize}
\end{itemize}
We adopt their quadrature sum, \fsysPct\%, as the systematic. The same runs widen the period error from the white-noise scatter of 68\,d to \PdTot\,d, a systematic of \PdSys\,d, which we propagate to the ephemeris (\S\ref{sec:predictions}). That scatter, the MCMC error of $^{+64}_{-63}$\,d and the 70\,d of the Laplace draws used for the ephemeris agree within their own noise.

These systematics are upper estimates, because the injected amplitudes are assumed and the noise is double-counted. The data themselves disfavour systematics of the injected size. The real $\chi^2$, 92.9, lies at the 12th percentile of the white-noise runs but at the 0.7th and 0.1th percentiles of the scan-angle and per-visit runs, of which only 15\% and 13\% pass the $\chi^2$ cut. The same applies to the period systematic. Without it the 3$\sigma$ bounds of \S\ref{sec:mass} would rise only from \bndSthree\ and \bndHthree\ to \bndSthreeNoSys\ and \bndHthreeNoSys.

\textbf{Coverage.} We repeated the test with \covN\ truths drawn from the orbit posterior, each refitted from the real best fit. The formal error of $f(M)$ covers \covFformalSixtyEight\% and \covFformalNinetyFive\% of them at 1 and 1.96$\sigma$. The adopted error, which includes the \fsysPct\% systematic, covers \covFpaperSixtyEight\% and \covFpaperNinetyFive\%, so the adopted error is conservative. It stays conservative when the true period is fixed anywhere from 3300 to 4200\,d, with $f(M)$ biased by $\le\covBoneBiasMax$\%. The adopted error does not cover scan-angle harmonics of 0.1\,mas taken without the $\chi^2$ cut, for which its coverage is \covKallNinetyFive\% at nominal 95\%, but the real $\chi^2$ argues against harmonics that large.

An inner white dwarf plus M dwarf (photocentre wobble $\le\covWobAmp$\,mas) does not bias $f(M)$ and adds at most \covWobScat\% scatter. A constant acceleration from an outer body would add \covAccAdd\% scatter per 0.1\,mas\,yr$^{-2}$ without raising $\chi^2$, so a faint or dark tertiary of that effect is not excluded.

We apply the DR4 \texttt{tentative\_parallax\_bias} ($-0.055$\,mas; \citealt{GaiaDR4}; cf.\ \citealt{ElBadry2026}). It lowers $f(M)$ by 1.3\% and $M_2$ by 0.010\,$\msun$, and moves the distance from \dist\ to \distZP\,pc. Results without it are listed in Table~\ref{tab:pns}.

\textbf{An independent 28-yr baseline.} The Tycho-2 position at epoch 1991.7, which shares no data with \gaia, matches the orbit-propagated DR4 position with $\chi^2=0.9$ for 2 d.o.f., against 5.1 for the barycentre alone. The discrimination is modest, with $\Delta\chi^2\approx4$, but the orbit passes a test that extends its time base from 5 to 28\,yr. This baseline runs from 1991.7 to the last DR4 transit in 2019.8, or 25.8\,yr to the DR4 reference epoch.

\textbf{Early transits.} The nine transits without an AGIS-used CCD include four at 2014.68--2014.78, before the retained astrometry starts, and seven of the nine have usable data. Restoring all usable CCDs of these transits gives \nTrPfourteen\ transits (code/p14\_early\_transits.py), and the restoration moves the dark-model period from \PdDarkSixteen\ to \PdPfourteen\,d and changes $f(M)$ by $\fPfourteenPct$\%. It costs an unremarkable $\Delta\chi^2=+\chiPfourteenCost$ for seven extra records, of which three share their time stamp with another record, so the seven add at most four independent epochs. The median $M_2$ of the equal mixture becomes \MtwoPf\ and $P(M_2>1.382)=\PgtWDPf$, and on route H these become \MtwoPfH\ and \PgtWDPfH. We keep the AGIS selection, because the reason for the exclusion is not documented, and quote this as a variant.

\textbf{Period profile.} The free-model MCMC has no defined autocorrelation estimate, so we also profiled $\chi^2$ in $P$, re-optimising all other parameters at each fixed period (code/profile\_period.py). The profile is close to parabolic, with $\Delta\chi^2\le1$ for $P=3511$--3649\,d and $\le4$ for 3449--3719\,d, matching the MCMC and Laplace intervals of $3584^{+64}_{-63}$\,d. The first range comes from interpolated crossings, and the last grid points inside it are 3524 and 3644\,d. Along the profile, the predicted RV for 2027 March--April stays within $-11.0$ to $-8.6\,\kms$ at $\Delta\chi^2\le1$ and within $-11.9$ to $-7.5$ at $\le4$, consistent with the prediction of \S\ref{sec:predictions}.

\textbf{Spectroscopic and astrometric orbits agree.} The RV amplitude agrees with the one predicted for a dark companion from $a_0$, $\varpi$, $P$, $e$ and $i$, with $\kappa=\kappaZP\pm\kappaZPerr$ on the zero-point-corrected parallax. This agreement fixes the 180$^\circ$ branch, and it yields the cleanest darkness statement in this paper (\S\ref{sec:dark}).


\section{The host star}\label{sec:host}
A 14-band SED fit with Castelli--Kurucz models \citep{Castelli2003} gives $T_{\rm eff}=5900^{+70}_{-50}$\,K and $L=0.689^{+0.028}_{-0.016}\,L_\odot$, and a radius of $R=0.794\pm0.008\,R_\odot$.
The fit has $\chi^2=14.2$ for 10 d.o.f., residuals $\le0.071$\,mag and no ultraviolet excess, with a $u$ residual of $-0.016$.
The spectroscopic metallicity indicators are:
\begin{itemize}
\item DR4 GSP-Spec \citep[calibrated;][]{RecioBlanco2023}: $T_{\rm eff}=5814$\,K, $\log g=4.43$, [M/H]$=-0.11$, [$\alpha$/Fe]$=0.03$;
\item our PHOENIX fit of the RVS mean spectrum: [Fe/H]+[$\alpha$/Fe]$=-0.11\pm0.05$;
\item XP: $-0.04$ \citep{Andrae2023}; \citet{Zhang2023} give $-0.22$ and $-0.17$, both flagged;
\item SkyMapper $u,v$: $-0.15\pm0.10$.
\end{itemize}
We adopt $T_{\rm eff}=5880\pm60$\,K and [Fe/H]$=-0.14\pm0.10$.
GSP-Spec lists a low-reliability [Ce/Fe]$=-0.44$, with no s-process enhancement.

No rotation period is detected. In five TESS sectors, one noisy sector excepted, no modulation at 0.5--4\,d exceeds a semi-amplitude of \apRotShortHi\,ppm, and injected signals of 1000\,ppm at periods up to 6\,d are recovered in four sectors. At 6.6--7.3\,d the simple-aperture light curves show \apRotSapLo--\apRotSapHi\,ppm, at half the TESS orbit, where instrumental signals are expected. Activity is low, implying an age $\gtrsim0.4$\,Gyr, and the kinematics are thin-disc, with probability 0.95 \citep{Bensby2014}.

We fit MIST \citep{Choi2016} and PARSEC \citep{Bressan2012} isochrones to ($T_{\rm eff}$, $L$, [M/H]$_{\rm eff}$), with [M/H]$_{\rm eff}$ following \citet{Salaris1993}, a Kroupa IMF, and one age prior of 1--10\,Gyr.
The two grids agree to 0.002\,$\msun$ for route S and 0.011\,$\msun$ for route H, the two host-mass routes defined below. We add a model term of $\pm0.035\,\msun$, or 4\%, to every route. \citet{Tayar2022} suggest $\approx$5\%, which changes $P$(NS) from \PNS\ to \PNStayar.

The star is unusually blue for its luminosity. Among the \cmdN\ main-sequence hosts of our DR4 census within 0.15\,mag of its $M_G$, it is bluer than \cmdBluer\%, with $(G_{\rm BP}-G_{\rm RP})_0=\cmdColour$ against a median of \cmdMedian. It is bluer than \cmdBluerNoExt\% of \cmdNnoext\ such hosts with no extinction correction applied to it. Extinction does not cause this, as the SED fit marginalises $E(B-V)$ over 0--0.03 and prefers 0. The blue colour is a model-independent fact, and it underlies route H below.

Normal field stars at this position are metal-poor. We take the \ftNfield\ Gaia DR3 dwarfs within 83\,pc with $M_G=5.10\pm0.15$ and RUWE$<1.2$. Among them, the \ftN\ colour twins with $|\Delta(G_{\rm BP}-G_{\rm RP})|<0.03$ and GSP-Spec metallicities have [M/H]$=\ftMH$, with a 16--84\% range of \ftMHlo\ to \ftMHhi, and none has [M/H]$\ge-0.25$. On the field colour--[M/H] relation, the host is \ftSig$\sigma$ too blue at its own DR3 GSP-Spec [M/H] of $\ftHostMH$, on the same scale, and only \ftNnsBluer\ of \ftNns\ near-solar field dwarfs is bluer (code/field\_twins.py). The twins, at $\approx$\ftTeff\,K, are however cooler than the host's spectroscopic $T_{\rm eff}$, and slightly brighter and redder, so they show that the position is anomalous at near-solar metallicity without fixing the host's own metallicity.

\begin{figure}
\centering\includegraphics[width=0.85\linewidth]{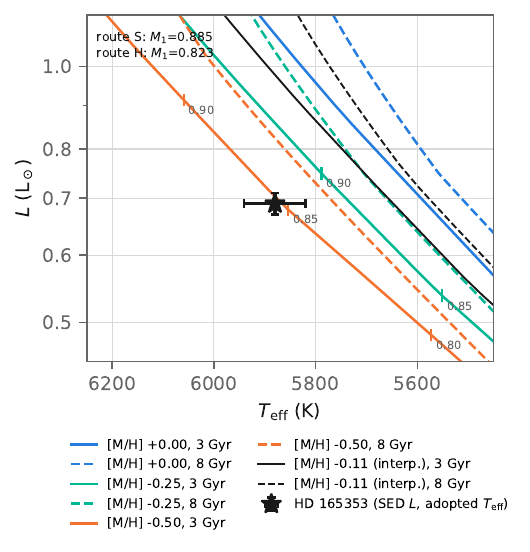}
\caption{HD\,165353 with MIST isochrones (3 and 8\,Gyr; [M/H]$=0$, $-0.11$, $-0.25$, $-0.5$). At its spectroscopic metallicity the star is $\approx$190\,K too hot for its luminosity at our adopted $T_{\rm eff}=5880$\,K.\label{fig:hrd}}
\end{figure}

The isochrone fit shows the corresponding tension (Fig.~\ref{fig:hrd}; Table~\ref{tab:m1}). At [M/H]$=-0.11$ the isochrones want the star $\approx190$\,K cooler at its luminosity. Equivalently, the star is $\sim$0.1--0.15\,dex underluminous at its $T_{\rm eff}$.
Holding both $T_{\rm eff}$ and [Fe/H] with tight errors of $\pm15$\,K and $\pm0.02$\,dex gives $\chi^2=51$--62 for three observables. With realistic errors the tension is $\approx2\sigma$, with $\chi^2\approx4$--5. The two routes are:
\begin{itemize}
\item \textbf{Route S} (spectroscopic inputs, with the [$\alpha$/Fe] error propagated): $M_1=\MoneS\pm\MoneSerr$, including the model term. The label refers to its inputs only: the fit does not reproduce the spectroscopic metallicity but pulls [M/H] to $-0.35$, below every spectroscopic indicator (Table~\ref{tab:m1}). The fit that holds the spectroscopic [Fe/H] gives $M_1=0.938$, which equals the host mass on the census scale of \S\ref{sec:pns}.
\item \textbf{Route H} (HR position only, metallicity free): $M_1=\MoneH\pm\MoneHerr$. It requires [M/H]$_{\rm eff}\approx-0.6$. One catalogue value agrees, the DR3 GSP-Spec ANN estimate of [M/H]$=-0.60$ with [$\alpha$/Fe]$=+0.16$ \citep{RecioBlanco2023}. This estimate is flagged, and its $T_{\rm eff}$ of 5439\,K is 400\,K below every other estimate, so we give it low weight, but it is the one direct indicator that supports route H. Every other indicator lies between $-0.22$ (\citealt{Zhang2023}, flagged) and $-0.04$, at least 0.38\,dex above route H.
\end{itemize}
Four explanations are possible:
\begin{enumerate}
\item The metallicity is biased. But the RVS sum constraint confines [M/H]$_{\rm eff}$ to between $-0.24$ and $-0.11$, and even its most $\alpha$-rich reading gives $M_1=0.868$. The SED fit's best node also prefers [$\alpha$/Fe]$=+0.4$.
\item $T_{\rm eff}$ is overestimated: letting it drop to $\approx5700$\,K at the measured [Fe/H] gives $M_1=0.938$, the opposite direction.
\item The models do not describe this star, and helium abundance and mixing length were not varied here. A helium-enriched host would have a lower mass at the same luminosity.
\item The host accreted mass while the companion's progenitor was losing it.
\end{enumerate}
On the fourth point, $a$ scales as the inverse of the total mass for slow isotropic mass loss. The orbit was then $\sim$2\,au, close enough for interaction.

For standard-helium fits, $M_1$ lies in 0.82--0.94 depending on which observable is trusted (Table~\ref{tab:m1}), and a helium-enhanced host would be lighter. Route S is itself a compromise that pulls [M/H] to $\approx-0.35$ and $T_{\rm eff}$ to $\approx5790$\,K. We give S and H equal weight. This weight is a choice, not a likelihood. The spectroscopic indicators favour route S, but route H also stands for a host that standard models do not describe, such as a helium-rich one (explanation 3 above), and no present datum tests that. The equal mixture is therefore the cautious headline, and we quote route S separately throughout ($P(M_2>1.382)=\PgtWDS$; \S\ref{sec:mass}). The median $M_2$ of the mixture exceeds 1.382 only if route S carries at least \wSmin\% of the weight, or \wSminPf\% with the early transits of \S\ref{sec:inject}.

The one nominally model-independent estimate comes from the GSP-Spec surface gravity, $\log g=4.43$, and our radius, $R=0.794\,R_\odot$. It gives $M_1\approx0.62\,\msun$, but we give it no weight. A 0.1-dex gravity error alone spans 0.49--0.78\,$\msun$, and this calibrated DR4 gravity may not be independent of the distance. The DR4 GSP-Phot distance of this star is 100.5\,pc, not 77\,pc. Among field dwarfs the calibrated GSP-Spec gravity correlates with the GSP-Phot absolute magnitude, in the sense that a too-large distance lowers it, an effect we have not quantified here. With $R$ known to 1\% and no asteroseismic or dynamical mass, there is at present no model-independent route to $M_1$ precise enough to matter for this star. This lack of a model-independent route to a precise host mass, not the orbit, is what limits $M_2$.

The spectroscopic evidence favours S, but there is a physical reason to keep H. Helium enhancement, for example from accreted He-rich ejecta of the companion's progenitor, makes a star hotter and more luminous at fixed mass. That would explain the HR anomaly and imply a mass below route S, towards H. A symmetric three-branch mixture adds the [Fe/H]-held branch at 0.938 and gives $M_2=\MtwoThree$, $P(M_2>1.382)=\PgtWDThree$ and $P$(NS)$=\PNSthree$. We quote both. The helium and accretion explanations are not quantified.

\begin{deluxetable*}{lcccc}
\tablecaption{Host mass by input set (MIST/PARSEC mean; statistical errors) with the fitted $T_{\rm eff}$ and [M/H] (MIST median)\label{tab:m1}}
\tablehead{\colhead{Inputs ($L=0.69\pm0.02$; 1--10\,Gyr unless noted)} & \colhead{$M_1$ ($\msun$)} & \colhead{$\chi^2_{\rm min}$} & \colhead{fitted $T_{\rm eff}$ (K)} & \colhead{fitted [M/H]}}
\startdata
\textbf{S}: $T_{\rm eff}$ 5880$\pm$60, [Fe/H] $-0.14\pm0.127$ & $0.885\pm0.026$ & 4.2--4.7 & 5789 & $-0.35$ \\
$T_{\rm eff}$ 5880$\pm$60, [Fe/H] $-0.14\pm0.10$, 2--11\,Gyr & $0.883\pm0.020$ & 6.1--6.7 & 5760 & $-0.30$ \\
same, 4--11\,Gyr & $0.859\pm0.017$ & 8.4--8.9 & 5739 & $-0.30$ \\
$T_{\rm eff}$ held (5880$\pm$15), 2--11\,Gyr & $0.866\pm0.016$ & 13--15 & 5863 & $-0.45$ \\
{[Fe/H]} held ($-0.11\pm0.02$) & $0.938\pm0.011$ & 7.9--10.5 & 5694 & $-0.10$ \\
both held, 2--11\,Gyr & $0.936\pm0.007$ & 51--62 & 5818 & $-0.20$ \\
RVS raw [Fe/H] $-0.53\pm0.10$, [$\alpha$/Fe] $+0.4$, 2--11\,Gyr & $0.868\pm0.022$ & 2.8--3.1 & 5791 & $-0.35$ \\
\textbf{H}: [M/H] free (HR position only) & $0.823\pm0.038$ & 0.04--0.05 & 5885 & $-0.60$ \\
DPAC \texttt{nss\_masses} & $0.848\,[0.815,0.880]$ & --- & --- & --- \\
\enddata
\end{deluxetable*}

\section{The companion mass}\label{sec:mass}
\begin{figure*}
\centering\includegraphics[width=0.85\linewidth]{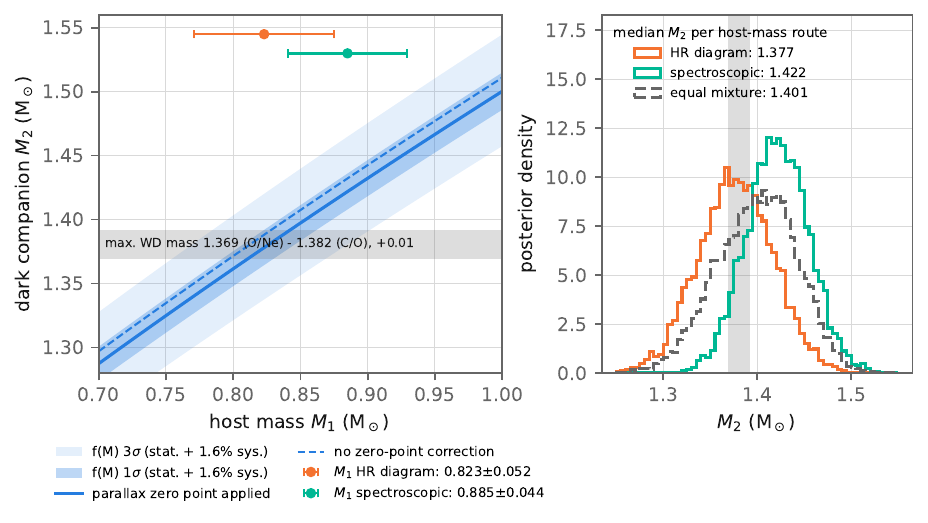}
\caption{Left: companion mass against host mass, with the parallax zero point applied (solid) and without it (dashed). Bands show 1$\sigma$ and 3$\sigma$ including the \fsysPct\% systematic.
The grey strip marks the maximum WD mass (1.369--1.382\,$\msun$, extended by 0.01 for illustration only, which enters no number; $P(M_2>1.392)=0.59$ for the equal mixture; rigid rotation can raise the limit to $\approx1.47\,\msun$, \citealt{Boshkayev2013}, but only for rotation near break-up). The two host-mass routes are marked at the top.
Right: $M_2$ posteriors for each route and for their equal mixture.\label{fig:masses}}
\end{figure*}

For a dark companion, $a_1=a_0/\varpi=3.73$\,au, from the free-model $a_0$ and the zero-point-corrected $\varpi$. $M_2$ rises by \dMdM\,$\msun$ per $\msun$ of host mass between $M_1=0.80$ and 0.90, and by 0.69--0.70 towards 0.95 (Fig.~\ref{fig:masses}). The posteriors are:
\begin{itemize}
\item route S: $M_2=\MtwoS\,[\MtwoSLo,\MtwoSHi]$, with $P(M_2>1.382)=\PgtWDS$;
\item route H: $M_2=\MtwoH\,[\MtwoHLo,\MtwoHHi]$, with $P(M_2>1.382)=\PgtWDH$;
\item equal mixture: $M_2=\Mtwo\,[\MtwoLo,\MtwoHi]$ (68\%) and $[\MtwoLoNF,\MtwoHiNF]$ (95\%), with $P(M_2>1.369)=\PgtONe$ and $P(M_2>1.382)=\PgtWD$.
\end{itemize}
These are posterior quantiles, not bounds, and they are calibrated only with respect to the host-mass prior. For mock orbits with host masses drawn from that prior, the 68\% and 95\% intervals of the mixture contain the true $M_2$ in \covMtwoMixSixtyEight\% and \covMtwoMixNinetyFive\% of cases, and $P(M_2>1.382)$ is reliable to \covRelMaxDev. The probability varies by only $\pm\covPsd$ between mock data sets: it restates the host prior and is not sharpened by the orbit. If the host is much lighter, with $M_1=0.71\,\msun$ as a helium-rich star could be, the 95\% interval misses the true $M_2$ in every mock. A single-route prior of $0.90\pm0.05\,\msun$ would then give $P(M_2>1.382)>0.9$ in \covFalseConfHe\% of mocks, and the equal mixture in none.

For bounds we minimise $M_2$ over the joint $n\sigma$ region in ($\ln f$, $M_1$), with the $f$ width from the profile likelihood plus the \fsysPct\% systematic.
Over this region $M_2$ is nearly linear in ($\ln f$, $M_1$). If the errors in $\ln f$ and $M_1$ are Gaussian and independent, these minima therefore equal one-sided bounds. The $f(M)$ tails are tested by injection (\S\ref{sec:inject}), but the host-mass tails are not, so the bounds are conditional on the host-mass model. The 2$\sigma$ and 3$\sigma$ lower bounds are \bndStwo\ and \bndSthree\ for route S, and \bndHtwo\ and \bndHthree\ for route H. A cruder bound, which does not depend on the route, is the minimum of $M_2$ over the full 3$\sigma$ range of $f(M)$ and any host mass $\ge0.68\,\msun$. This bound is $1.232\,\msun$, and we proved it in Lean~4.
Our central value agrees with the DPAC DR4 \texttt{nss\_masses} value of 1.39 for $M_1=0.85$ (\S\ref{sec:priorart}). What this paper adds to the mass is its error budget and the host-mass analysis.

If the companion is a single WD, it is ultramassive: restricted to $M_2<1.382$, the posterior puts $\approx0.95$ above 1.30 on route H and $>0.99$ on route S, and the WD would have a dynamical mass. It would then be among the most massive WDs with an orbit-based mass. Sirius\,B has $1.018\pm0.011\,\msun$ \citep{Bond2017}, and the probable ultramassive WD companions of \citet{Yamaguchi2024} have $\gtrsim1.2\,\msun$. By contrast, the most massive WDs known, at $\approx$1.33--1.37\,$\msun$ \citep{Caiazzo2021}, have masses from photometry and spectroscopy.
\textbf{A massive WD is therefore not excluded by \gaia\ data.}

\section{Is the companion dark?}\label{sec:dark}
\subsection{A model-free light limit}
$K$ is measured from the host's lines, whereas a luminous companion pulls the photocentre towards itself. The photocentre orbit is then $a_0=a_1(B-\beta)/B$, with $B=M_2/(M_1+M_2)\approx0.62$ and $\beta$ the companion's fraction of the $G$-band light. For a companion that adds no lines at the host's velocity in the RVS window, $\kappa=1-\beta/B$. With $\varpi$ corrected for the zero point, as for every mass in this paper, the empirical quantiles of the MCMC posterior of $\kappa$ give $\beta<\betaTwo\%$ at 97.7\% and $<\betaThree\%$ at 99.87\%, almost independent of $M_1$ and of any stellar model, whereas a Gaussian $\kappa$ would give 3.4\% for the second limit. Without the zero point both limits would be about 0.26 percentage points tighter (1.9\% and 2.9\%).

The posterior median of $\beta$ is slightly negative, and requiring $\beta\ge0$ gives $\beta<\hmBetaPhys\%$ (97.7\%). The 99.87\% values rest on few chain samples and are indicative only, and for $\beta\ge0$ they are $\approx3.4$--3.7\%, depending on the estimator. The free-model chain has no defined autocorrelation estimate, but its $\kappa$ width agrees with the profile likelihood. On the fitted parallax, before the zero point, the profile $\chi^2$ at $\kappa=1$ is only 0.33 above the best fit ($\kappa=1.012$). These limits are statistical: the systematic modes of \S\ref{sec:inject} have not been propagated into $\kappa$.

The RVS errors are left unscaled, although $\chi^2_{\rm RV}=16.8$ for 34 epochs suggests that they are $\approx$35--40\% too large if the epochs are independent, so this limit is conservative. The limit covers hot WDs and M dwarfs, while a solar-type companion, whose blended lines would dilute $K$ as well, is excluded separately by the photocentre test below.

\subsection{Luminous stars and luminous multiples}
In the spirit of the AMRF triage of \citet{Shahaf2019}, a single MS companion, or an MS twin pair, can produce at most a 34\,mas photocentre orbit, against $48.5\pm0.7$\,mas observed, a difference of $\approx20\sigma$.
Hiding the companion requires splitting its mass among fainter stars in an unresolved inner system.
We model the host with PARSEC and add $n=1$--6 MS stars whose total mass is set self-consistently, since their light shrinks the photocentre orbit through the relation above.
We test each configuration against $a_0$, the colour--magnitude position and the 2MASS/WISE colours:
\begin{itemize}
\item $n=1$--3 have no self-consistent solution;
\item $n=4$ ($4\times0.50\,\msun$) is excluded at 7.7$\sigma$ in $K_s$ (8.4$\sigma$ in W2);
\item $n=5$ ($5\times0.32$) and $n=6$ ($6\times0.26$) are excluded at 4.3$\sigma$ and 3.7$\sigma$ in $K_s$ (5.0$\sigma$ and 4.4$\sigma$ in W2). The RV-to-photocentre ratio $\kappa$ disfavours them at \hmKapFive$\sigma$ and \hmKapSix$\sigma$ with empirical M-dwarf magnitudes \citep{PecautMamajek2013} (4.0$\sigma$ and 2.9$\sigma$ with PARSEC), so their exclusion rests on the infrared.
\end{itemize}
For $n\ge4$ we tested equal-mass splits only. In $G$ the equal split is within 5\% of the faintest split for every $n$ we tried, but we have not shown that it is also the least detectable in the infrared. The IR exclusions use PARSEC $K_s$ and W2 fluxes, and with the empirical sequence the W2 excess is \hmWtwoFive$\sigma$ and \hmWtwoSix$\sigma$ for five and six stars, and \hmWtwoSeven$\sigma$ for seven or eight stars of $\le0.2\,\msun$. Dynamics limits all of them: with periastron at $\approx2.9$\,au, \citet{Mardling2001} requires $a_{\rm in}\le\hmRoomAin$\,au, or $P_{\rm in}\le\hmRoomPin$\,d, so five or more M dwarfs would have to share a stable hierarchy inside that separation. We have not tested whether such hierarchies can be stable, so multiples of nine or more stars, and unequal splits beyond those tested, are not excluded by our data.

\textbf{A machine-checked version of the simplest cases.} The cases $n=1$--3 can be stated without a stellar-evolution model. We assume only that the $G$-band flux of a main-sequence star does not decrease with mass and is at least that of the \citet{PecautMamajek2013} dwarf sequence. Then, for any unseen mass $\ge1.20\,\msun$, a single star would outshine the whole system threefold, any two stars sharing the mass would emit at least 11.8\% of the system's $G$ light, and any three at least 2.8\%, for every split of the mass and not only equal ones. All three exceed the \betaTwo\% limit above, and the \hmBetaPhys\% limit for $\beta\ge0$. We checked these inequalities in exact rational arithmetic and proved them in Lean~4.

The one- and two-star results hold for any unseen mass down to $1.0\,\msun$, and so also for lighter, helium-rich hosts, and they survive a sequence 0.5\,mag fainter. The three-star result is weaker, and against the \betaThree\% limit at 99.87\% it needs an unseen mass $\ge1.24\,\msun$. The proof takes the light limit as an input and covers main-sequence stars only. It says nothing about four or more stars, for which the light floor is 0.02\%, or about companions that contain a white dwarf. An inner white-dwarf pair and a white dwarf with an M dwarf remain allowed.

\subsection{Infrared excess (WISE and SPHEREx)}
\begin{figure*}
\centering\includegraphics[width=0.85\linewidth]{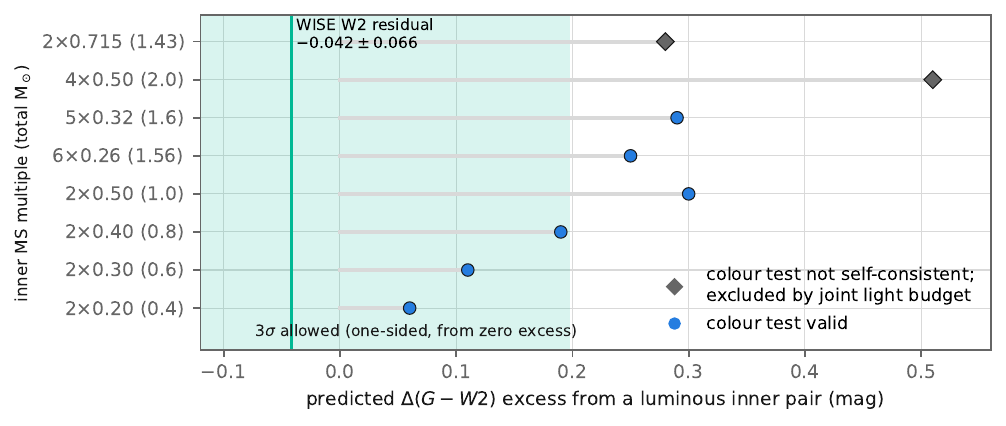}
\caption{Predicted $G-W2$ excess for unresolved inner MS multiples, compared with the observed W2 residual; the shading marks the region allowed at 3$\sigma$ (one-sided, measured from zero excess). Diamonds mark configurations excluded by the joint light budget rather than by the colour test.\label{fig:lightbudget}}
\end{figure*}

Against the dark-companion host model, the WISE W2 residual is $\Delta(G-W2)=-0.042\pm0.066$\,mag, and the SPHEREx 4.4--5.0\,$\mu$m residual is $-0.12\pm0.07$\,mag (Fig.~\ref{fig:lightbudget}).
\begin{itemize}
\item Configurations carrying $\ge1.43\,\msun$ are excluded at 3.5--4.4$\sigma$.
\item A pair of 0.5\,$\msun$ M dwarfs (1.0\,$\msun$ total) is excluded at 4.2--4.6$\sigma$.
\item A pair of 0.4\,$\msun$ M dwarfs is disfavoured at 2.7--2.9$\sigma$, and lighter pairs are allowed; all carry $\le0.8\,\msun$.
\end{itemize}
The M-dwarf W2 fluxes are PARSEC model values, not empirically calibrated \citep[cf.][]{Mann2019}. SPHEREx reads 7\% below W2 at this brightness, so W2 is the primary limit.

\subsection{Composite spectrum, hot WD, geometry}
\textbf{Composite spectrum.} \citet{Houk1978} classified the star G5/8(III)(+F) from objective-prism plates. Luminosity class III is inconsistent with $M_G=5.10$, and an F-type companion is excluded by the CMD and SED.

\textbf{Hot WD.} A young ultramassive WD would be invisible in the optical but bright in the far-UV.
Using C/O and O/Ne models within their tabulated range \citep[cf.][]{Camisassa2019}:
\begin{itemize}
\item cooling ages $\le0.3$\,Gyr give FUV$\approx13.7$--17, against $\sim$20 for the G dwarf;
\item a 1.35\,$\msun$ O/Ne WD is already fainter than the host by 1\,Gyr.
\end{itemize}
No UV data exist, so a WD with a cooling age $\lesssim0.3$--0.5\,Gyr is untested, and the host age ($\gtrsim0.4$\,Gyr) disfavours it.

\textbf{Geometry.} At $i=\inc^\circ$ the projected separation at conjunction is 1.6--5\,au, so neither self-lensing nor eclipses can occur.

\subsection{What remains}\label{sec:remain}
Apart from the untested high-order M-dwarf multiples of \S\ref{sec:dark}, four possibilities remain:
\begin{enumerate}
\item[(a)] a single NS;
\item[(b)] a single massive WD (allowed while $M_2\lesssim1.38\,\msun$);
\item[(c)] an inner double WD;
\item[(d)] an inner WD plus an M dwarf of $\lesssim0.4\,\msun$.
\end{enumerate}
Mass alone cannot exclude (c) or (d), and neither can any present datum. A pair of WDs passes the $G$-band limit once each is older than $\approx\hmPairGAgeMyr$\,Myr and adds $<0.05$\,mag in $u$ after $\approx0.1$\,Gyr, and no ultraviolet data exist.

Such a pair must fit inside $\hmRoomAin$\,au, and with $P_{\rm in}\gtrsim\hmGWhours$\,h it does not merge within 3\,Gyr. Its only dynamical trace is a wobble of the host at half the inner period. The wobble is at most $\hmWobPeri\,{\rm m\,s^{-1}}$ near periastron for $P_{\rm in}=\hmRoomPin$\,d, below $1\,{\rm m\,s^{-1}}$ for $P_{\rm in}<\hmWobPinOne$\,d, and $\lesssim\hmWobAst\,\mu$as in position. \gaia\ and the present velocities cannot see this wobble, so the good single-Keplerian fit does not test (c). For (d), $\kappa$ and W2 allow an M dwarf of up to $\approx\hmMdMaxKappa$--\hmMdMaxWtwo\,$\msun$ at $2\sigma$. Both (c) and (d) enter our prior explicitly (\S\ref{sec:pns}).

\section{Neutron star or white dwarf?}\label{sec:pns}
\subsection{Prior}
We fit a mixture model to the $M_2$ likelihoods of the \nfit\ quality-cut long-period ($P\ge100$\,d) dark companions of MS hosts in our DR4 census of orbits within 500\,pc (Appendix~\ref{app:census}).
The census quality cut keeps $P<2200$\,d, with a median of 942\,d and a maximum of 2198\,d. HD\,165353, at $P\approx3600$\,d, fails the cut only through its period, so the prior is extrapolated in period. Refitting with only the \npmin\ objects at $P>1000$\,d gives $P$(NS)$=\PNSpmin$, with a node range of \PNSpminLo--\PNSpminHi. The components are:
\begin{itemize}
\item a WD component: flat to a cut-off, then a Gaussian tail, plus an optional uniform shelf up to the WD maximum;
\item an inner double-WD component, whose weight $f_{\rm ww}$ is relative to the WD component (zero below 0.8\,$\msun$). The fitted sample has \nWDhigh\ members at 0.8--1.38\,$\msun$ and \nWDlow\ more at 0.3--0.8 under the same cuts, so $f_{\rm ww}=0.01$ corresponds to \rFidPctAll\% of all such census WD companions, and 0.1 to \rBPctAll\%;
\item an inner WD + M-dwarf component (weight $f_{\rm wm}$), with the WD drawn from the same WD component and the M dwarf uniform in 0.08--0.40\,$\msun$, the range allowed by the IR. This component is added when the target is scored, with a fixed $f_{\rm wm}$, and is not part of the census fit;
\item an NS Gaussian (mean 1.25--1.7, width 0.08--0.18\,$\msun$);
\item a black-hole component.
\end{itemize}
We keep the \nodesFid\ grid nodes within $\Delta\ln L<2$ of the best and quote the median $P({\rm NS}\mid M_2,{\rm dark})$ and its range over them. This median summarises the sensitivity to the population model and is not a probability marginalised over that model. The expectation--maximisation fit splits the joint WD weight between single and inner-pair WDs in the ratio $1:f_{\rm ww}$. An earlier version of this paper (v16) inflated the WD group by a factor $1+f_{\rm ww}$ per iteration, and the fix changes the fiducial values by $\le0.01$.
We combine the result, in odds, with three further terms:
\begin{itemize}
\item an eccentricity factor, BF$_e=0.7$, from comparing census WD-mass companions in this period range (giving 0.72--0.80) with a broad NS eccentricity distribution. An accretion-induced-collapse-like NS distribution gives $\approx0.4$, which is a variant;
\item kinematics and radio/X-ray limits, each with a factor of 1.
\end{itemize}
The fiducial prior has WD maximum 1.38\,$\msun$ and $f_{\rm ww}=f_{\rm wm}=0.01$.
The prior has five stated weaknesses. First, the census cannot separate a high-mass WD shelf from the low-mass end of an NS distribution. The best node puts a flat shelf from 0.8 to 1.38\,$\msun$, so \shelfFrac\% of its WD weight lies in 1.2--1.38\,$\msun$ \citep[cf.][]{Kilic2020,Hallakoun2024}. \citet{Yamaguchi2026hier} infer that only $\sim$1\% of the intrinsic \gaia\ WD+MS population hosts WDs above 0.8\,$\msun$, which such a shelf may overstate. Second, the NS component is anchored by the 57 census members with $M_2\ge1.25\,\msun$, most of which have no published follow-up, and it is not calibrated on confirmed NSs. Third, the census uses a solar-metallicity mass--luminosity $M_1$, which for this unusually blue star differs from our isochrone masses, a point we treat next.

Fourth, the census does not by itself detect an NS component. At $f_{\rm ww}=0.01$ a fit without NSs is worse by $\Delta\ln L=\dlnLnullFid$. Once $f_{\rm ww}$ is free, however, the best fit without NSs, at $f_{\rm ww}=\rNullBest$, is worse than the best fit with them, at $f_{\rm ww}=\rAltBest$, by only $\Delta\ln L=\dlnLnullFree$ for three more parameters. The census needs either NSs or a larger inner-pair fraction near 1.2--1.4\,$\msun$, and it cannot tell which. Counted by parameters, the fit without NSs is the more economical.

Fifth, the stated IPD harmonic-amplitude cut of Appendix~\ref{app:census} could not be applied to the fitted sample, whose census table has no value for 401 of 402 rows. From the \gaia\ DR4 all-source astrometry, \nIPDfail\ of these rows fail the cut, including \nIPDanchorFail\ of the 57 NS anchors. Refitting without them, on \nIPDkeep\ rows (code/census\_ipd.py), changes $P$(NS) from \PNS\ to \PNSipd\ for the route mixture and from \PNScs\ to \PNSipdCs\ on the census scale, two scales that we define below.

Two further limitations apply to every census number. Each member's $M_2$ likelihood is a histogram of transformed orbit draws (Appendix~\ref{app:census}), so it carries the Jacobian of that transformation as an implicit prior on $M_2$ that we have not divided out. The mixture is also fitted to the selected sample without a selection-efficiency term, so its class proportions need not carry over to a target whose period lies outside the fitted range.

\subsection{Result: two host-mass scales}
\begin{figure}
\centering\includegraphics[width=0.85\linewidth]{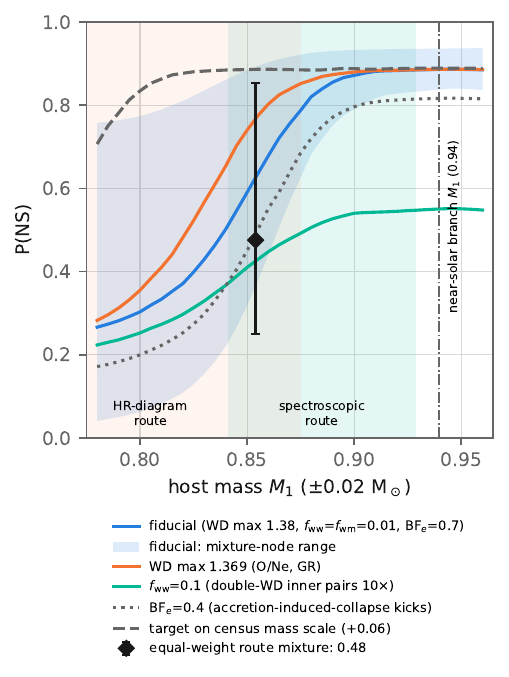}
\caption{$P$(NS) against host mass known to $\pm0.02\,\msun$: the fiducial prior (shaded: mixture-node range) and four variants; the dashed curve places the target on the census mass relation ($M_2+0.06$; census scale). The diamond is the equal-weight route mixture (\PNS), plotted at the mean $M_1$. The dash-dotted line marks the census-scale host mass (0.94), where the fiducial curve gives \PNSfeh.\label{fig:pns}}
\end{figure}

Table~\ref{tab:pns} and Fig.~\ref{fig:pns} give the result. $P$(NS) depends on which host mass is right, and we give it on two scales. One uses our isochrone routes and their mixture, and the other places the target on the mass scale of the census itself.

\textbf{Census scale: $P$(NS)$\approx\PNScs$.} The census and its prior assign host masses from the solar-metallicity \citet{PecautMamajek2013} relation, which gives $\censusMone\,[0.90,0.98]$ and $M_2=\censusMtwo$ for this star. This census mass is not our best host mass: route S gives \MoneS\ (\S\ref{sec:host}), 0.05\,$\msun$ lower. We keep this scale because it treats the target exactly as the prior's own members are treated, and we regard it as the upper case.

We place the target on that relation in three ways. The census's own $M_2$ likelihood for this row, built from the catalogue orbit exactly as each member enters the fit, gives \PNScsRow. Our refitted $f(M)$ with the census $M_1$ gives \PNScsMone. The fiducial curve at the [Fe/H]-held mass, $M_1=0.94\pm0.02$ with no shift, gives \PNSfeh. The value we quote, $P$(NS)$=\PNScs$ with a node range of \PNScsNodeLo--\PNScsNodeHi, is our equal S+H route mixture moved by $+0.06\,\msun$ in $M_2$ onto the relation. This shifted mixture keeps the width of the present host-mass uncertainty, and it lies within the range \PNScsRow--\PNSfeh\ of the three direct placements. The quoted value is therefore a blend of placements, not a single posterior. On this scale $M_2=\csMtwo$ and, without any population prior, $P(M_2>1.382)=0.93$--1.00, with 0.93 for the census-row placement.

Across single prior variants the quoted value spans 0.43--0.83 (Table~\ref{tab:pns}, census-scale block), overlapping the route-mixture range. At $M_1=0.94$, $f_{\rm ww}=0.1$ lowers it to 0.55, while BF$_e=0.4$ gives 0.82 and a WD maximum of 1.369 gives 0.89 (Fig.~\ref{fig:pns}). Because the mass already excludes a single WD on this scale, $P$(NS) here is set mainly by the assumed ratio of NSs to inner WD pairs. The inner-pair fractions are assumed, not fitted, so on this scale $P$(NS) is in effect the assumed ratio.

We know of no measurement of the fraction of such inner pairs among wide companions of solar-type stars at these periods, and population synthesis does not fix the ratio either. The low-kick NS channels of \S\ref{sec:formation} retain only 0.02--0.07\% of trials. We therefore show $f_{\rm ww}$ and $f_{\rm wm}$ from 0 to 0.1 (Table~\ref{tab:pns}), over which the census-scale value falls from 0.82 to 0.43. We also refit the census at $f_{\rm ww}$ up to 0.25, or \rDPctAll\% of census WDs, where the census-scale value falls to \PNSrDCs\ (Table~\ref{tab:pns}).

This scale assumes that the host has the mass of a solar-metallicity dwarf of its luminosity, which needs $T_{\rm eff}=5694$\,K against the measured $5880\pm60$\,K. The star is a CMD outlier (\S\ref{sec:host}), so the census relation does not describe its colour. The direct evaluation at the [Fe/H]-held mass, which gives \PNSfeh\ and moves nothing across the prior's WD cut-off, shows that the census-scale value does not depend on the shift.

\textbf{Isochrone routes: $P$(NS)$=\PNSS$ (S), \PNSH\ (H), \PNS\ (equal mixture).} Route S, with $M_1=\MoneS$, gives $P$(NS)$=\PNSS$. Route H, with $M_1=\MoneH$, gives \PNSH\ and stands for a host that is metal-poor or that standard models do not describe, such as a helium-rich one (\S\ref{sec:host}). Their equal mixture gives $P$(NS)$=\PNS$, with a node range of \PNSlo--\PNShi, and $M_2=\Mtwo$, and the symmetric three-branch mixture gives \PNSthree. With the census refitted at a larger inner-pair ratio, the equal mixture gives \PNSrA\ ($f_{\rm ww}=0.03$), \PNSrB\ (0.1; \rBPctAll\% of census WDs), \PNSrC\ (0.15) and \PNSrD\ (0.25), and route H gives \PNSrBH\ at 0.1.

No measurement fixes this ratio for companions like this one. The nearest measured quantity is the close double-WD fraction of field WDs. This fraction is $0.095\pm0.020$ at separations $\lesssim4$\,au \citep{Maoz2018} and 9\% inside 0.4\,au \citep{AdamanePallathadka2026}, and it is 39 of 625 DA WDs in the SPY survey \citep{Napiwotzki2020}. Taken at face value, these fractions correspond to $f_{\rm ww}\approx0.18$--0.27 in our notation (the refits at 0.15 and 0.25 correspond to \rCPctAll\% and \rDPctAll\% of census WDs), at or beyond our largest refitted ratio. There $P$(NS) is $\lesssim0.05$ for the route mixture and $\lesssim0.06$ on the census scale, interpolating between the refits at 0.15 and 0.25, and \PNSrD\ at 0.25.

This fraction is an upper reference, not the rate for this system. Only pairs with a total mass near 1.4\,$\msun$ qualify, as two WDs of $\approx0.7\,\msun$ do. The pair must also have survived inside $\approx0.6$\,au with a solar-type star left on the present 2.9--9.2-au orbit, which \citet{Shariat2026demog} consider difficult but not excluded \citep[cf.][]{Toonen2020,Shariat2023,Shariat2025}. We have quantified neither cut. About 13\% of solar-type stars are hierarchical multiples \citep{Tokovinin2014}. We found no known system of a solar-type star with an unresolved close WD pair at a few au.

We also average the five census refits, at $f_{\rm ww}=0.01$--0.25 with equal weight each, by their likelihoods. This average gives $P$(NS)$=\PNSlwS$ for route S, \PNSlwH\ for route H, \PNSlwMix\ for the mixture and \PNSlwCs\ on the census scale. These values, not the fiducial ones, are what the census supports if the five refitted ratios are weighted equally. This weighting is itself a prior on the ratio, and other weightings within that range give different values.

\textbf{What decides.} The [Fe/H] of one high-resolution spectrum decides whether route H can stand for a metal-poor star (\S\ref{sec:predictions}). If [Fe/H] is near-solar, what remains open is whether standard models describe the star, for example through its helium content, which no spectrum of a G dwarf measures, and the star's age is the practical test. A spectrum does not by itself decide NS against WD, because the inner pairs remain. On the isochrone curve, $P$(NS) rises with host mass, from \PNScurveCa\ at $M_1=0.80$ through \PNScurveCb\ at 0.84 and \PNScurveCd\ at 0.88 to a plateau of \PNScurveCf\ above 0.90. The plateau stays below 1 because of the inner pairs (c) and (d).

Of all prior choices the inner-pair ratio moves $P$(NS) most, to zero on either scale at $f_{\rm ww}=0.25$. The host mass is next, with \PNScurveCa--\PNScurveCf\ along the isochrone curve, and no other single variant moves $P$(NS) by more than 0.14, or 0.11 on the census scale (both from BF$_e=0.4$). Across the prior variants of Table~\ref{tab:pns} for the WD maximum, the inner-pair fractions, the eccentricity factor, the zero point, the isochrone floor and the census period range, the route-mixture value ranges from \PNSallLo\ to \PNSmpHi. Combining variants and route weightings gives \PNSjointLo--\PNSjointHi\ at the fiducial inner-pair ratio, and the refitted census extends the range down to \PNSrD. The census likelihood is flat in $f_{\rm ww}$, with $\Delta\ln L<0.4$ over 0.01--0.25. Its formal maximum is at $f_{\rm ww}=0.15$, where $P$(NS) is \PNSrC\ for the route mixture and \PNSrCCs\ on the census scale, so the fiducial sits at the NS-favourable end of what the census allows.

Of the 57 NS-range anchors of the prior, only 14 have a measured DR4 RVS epoch scatter. Five of those 14, or \anchorFailPct\%, exceed their dark-orbit prediction by 2--22 times (hierarchical or spurious). RV follow-up of DR3 astrometric candidates above 2\,$\msun$ likewise found all but the known objects to be spurious \citep{Simon2026}. Refitting without the five failing anchors changes $P$(NS) from \PNScs\ to \PNSvetCs\ on the census scale and from \PNS\ to \PNSvetEq\ for the route mixture. This refit drops six fit rows, as one flagged row lies just below 1.25. Also dropping the rows flagged only by an approximate scatter, 13 fit rows and 10 anchors in all, gives \PNSvetAllCs\ and \PNSvetAllEq. If the untested anchors fail at the same rate, the NS weight scales by 0.64 and $P$(NS) becomes $\approx$\PNSscaleCs\ and \PNSscaleEq.
These numbers are prior-dominated, not measurements. The probabilities that use no population prior are those of \S\ref{sec:mass}, and of \S\ref{sec:host} for three branches.

\begin{deluxetable*}{lcc}
\tablecaption{$P(\mathrm{NS})$ by host-mass scale, host-mass route and prior variant (the census-scale block comes first; rows after the route-mixture headline apply to the mixture unless labelled)\label{tab:pns}}
\tablehead{\colhead{Variant (all rows: WD max 1.38, $f_{\rm ww}=f_{\rm wm}=0.01$, BF$_e$=0.7 unless noted)} & \colhead{$P$(NS)} & \colhead{node range}}
\startdata
\textbf{Census scale: target on the census relation} & \textbf{\PNScs} & \textbf{\PNScsNodeLo--\PNScsNodeHi} \\
\quad census-row likelihood / census $M_1$ with our $f(M)$ / [Fe/H]-held $M_1=0.94\pm0.02$ & \PNScsRow\ / \PNScsMone\ / \PNSfeh & --- \\
\quad \textit{Census-scale prior variants} (shifted mixture / [Fe/H]-held $M_1$; node range of the former): & & \\
\quad WD max 1.369 (O/Ne) & 0.83 / 0.89 & 0.76--0.93 \\
\quad $f_{\rm ww}=0.03$ & 0.70 / 0.77 & 0.60--0.84 \\
\quad $f_{\rm ww}=0.1$ & 0.51 / 0.55 & 0.41--0.66 \\
\quad $f_{\rm wm}=0$ & 0.82 / 0.92 & 0.74--0.94 \\
\quad $f_{\rm wm}=0.03$ & 0.73 / 0.82 & 0.64--0.90 \\
\quad $f_{\rm wm}=0.1$ & 0.59 / 0.66 & 0.48--0.81 \\
\quad $f_{\rm ww}=f_{\rm wm}=0.1$ & 0.43 / 0.46 & 0.33--0.60 \\
\quad BF$_e=0.4$ & 0.68 / 0.82 & 0.58--0.87 \\
\quad No parallax zero point & 0.82 / 0.89 & 0.76--0.93 \\
\textbf{Isochrone routes: equal mixture of routes S and H} & \textbf{\PNS} & \textbf{\PNSlo--\PNShi} \\
S : H $=$ 2 : 1 & \PNSSH & --- \\
Route S only / route H only & \PNSS\ / \PNSH & --- \\
Three branches (S, H, [Fe/H]-held) & \PNSthree & \PNSthreeLo--\PNSthreeHi \\
WD max 1.369 (O/Ne) & \PNSone & \PNSoneLo--\PNSoneHi \\
$f_{\rm ww}=0.03$ / 0.1 & \PNSfwwA\ / \PNSfwwB & \PNSfwwALo--\PNSfwwAHi\ / \PNSfwwBLo--\PNSfwwBHi \\
$f_{\rm wm}=0$ / 0.03 / 0.1 & \PNSfwmZero\ / \PNSfwmA\ / \PNSfwmB & \PNSfwmZeroLo--\PNSfwmZeroHi\ / \PNSfwmALo--\PNSfwmAHi\ / \PNSfwmBLo--\PNSfwmBHi \\
$f_{\rm ww}=f_{\rm wm}=0.1$ & \PNSpairs & \PNSpairsLo--\PNSpairsHi \\
Census refitted at $f_{\rm ww}=0.03$ (census scale / route mixture) & \PNSrACs\ / \PNSrA & \PNSrALo--\PNSrAHi \\
Census refitted at $f_{\rm ww}=0.1$ (\rBPctAll\% of census WDs) & \PNSrBCs\ / \PNSrB & \PNSrBLo--\PNSrBHi \\
Census refitted at $f_{\rm ww}=0.15$ (\rCPctAll\%) & \PNSrCCs\ / \PNSrC & \PNSrCLo--\PNSrCHi \\
Census refitted at $f_{\rm ww}=0.25$ (\rDPctAll\%) & \PNSrDCs\ / \PNSrD & \PNSrDLo--\PNSrDHi \\
IPD harmonic cut enforced (\nIPDkeep\ fit rows; census scale / route mixture) & \PNSipdCs\ / \PNSipd & --- \\
BF$_e=0.4$ & \PNSbfe & \PNSbfeLo--\PNSbfeHi \\
No parallax zero point & \PNSnoZP & \PNSnoZPLo--\PNSnoZPHi \\
Census fit restricted to $P>1000$\,d & \PNSpmin & \PNSpminLo--\PNSpminHi \\
Isochrone floor 5\% (routes $\pm0.051/0.058$) & \PNStayar & --- \\
Prior refitted without RV-inconsistent anchors (census scale / route mixture) & \PNSvetCs\ / \PNSvetEq & --- \\
NS weight scaled by the anchor failure rate, 0.64 (census scale / route mixture) & \PNSscaleCs\ / \PNSscaleEq & --- \\
Census fit restricted to $P>1000$\,d, census scale & \PNSpminCs & \PNSpminCsLo--\PNSpminCsHi \\
\enddata
\tablecomments{Census-scale variant rows: code/pns\_nearsolar\_variants.py (independent Monte Carlo draws; its fiducial shifted value, 0.79, equals the quoted one). Unless labelled ``refitted'', the $f_{\rm ww}$ and $f_{\rm wm}$ variants re-split the fitted WD weight at the new ratio without refitting the NS weight; a refit lowers that weight, so they are upper estimates. $f_{\rm ww}$ is relative to the WD component above 0.8\,$\msun$: 0.01, 0.1 and 0.25 correspond to \rFidPctAll\%, \rBPctAll\% and \rDPctAll\% of all census WD companions of the fit selection.}
\end{deluxetable*}

\subsection{Radio, X-ray and $\gamma$-ray limits}\label{sec:signatures}
The non-detections are:
\begin{itemize}
\item X-ray (0.2--2.3\,keV): eRASS1 records \epXcounts\ counts at the position in \epXexp\,s, where \epXbkg\ are expected from background, so $L_X<\epXlum\,$erg\,s$^{-1}$ ($3\sigma$; power law of photon index 2);
\item radio: the forced RACS-mid flux at the position is $-0.07\pm\epRacsMidRms$\,mJy, i.e.\ $<\epRacsMid$\,mJy ($3\sigma$) at 1.37\,GHz ($L_{1400}<0.003$\,mJy\,kpc$^2$), fainter than \epAtnfFracMid\% of the \epAtnfN\ ATNF pulsars with a 1.4-GHz luminosity;
\item $\gamma$-ray: \textit{Fermi}-LAT $L_\gamma<1.8\times10^{30}\,$erg\,s$^{-1}$ (approximate);
\item pulsars: no ATNF pulsar within 50$'$.
\end{itemize}
These limits do not discriminate. A non-recycled NS as old as the host is far past the radio death line \citep{Chen1993}, and most pulsars do not beam towards us. Wind accretion gives $L_{\rm acc}\approx\epAccLo$--$\epAccHi\,$erg\,s$^{-1}$ for a solar wind, below the limit and comparable to a quiet corona. The X-ray limit would have revealed a blackbody NS hotter than $\approx\epNsTone\times10^5$\,K, i.e.\ younger than $\sim$1\,Myr, which is not expected here. A $\gamma$-ray millisecond pulsar at 77\,pc would exceed the \textit{Fermi} limit \epGamRatio-fold, but no recycling is expected in a 9.8-yr orbit. X-ray and low-frequency radio searches of other \gaia\ NS candidates have likewise found nothing \citep{Sbarufatti2024,Brylyakova2026}.

\subsection{Formation}\label{sec:formation}
\begin{itemize}
\item Kicks drawn from \citet{Hobbs2005} leave essentially no bound system at this period; the survivors have $e\gtrsim0.9$.
\item Low-kick channels (electron-capture SNe, \citealt{Podsiadlowski2004}; fallback; accretion-induced collapse, \citealt{Nomoto1991}) leave 0.3--0.6\% of systems in the observed period window; 6--12\% of those have the observed $e$, i.e.\ 0.02--0.07\% of all trials. They tend to make $\approx1.25\,\msun$ NSs, in mild tension with $M_2\approx1.40$.
\item A WD needs no kick, but its $e=0.52$ must be primordial or pumped, as for Sirius\,AB \citep{Bond2017}.
\item A COSMIC/BSE synthesis \citep{Breivik2020,Hurley2002} produced no system in the $(P,e)$ window of either class. Without the eccentricity cut, its 1--4 systems per variant are all NSs.
\end{itemize}
For a WD, slow mass loss implies a progenitor orbit of $\sim$2\,au. For an SN, the pre-explosion separation must lie on the present orbit (2.9--9.2\,au). In either case the progenitor (initially $\gtrsim6$--8\,$\msun$) must have avoided engulfing the host. This puzzle is shared with other wide \gaia\ NS and ultramassive-WD binaries \citep{ElBadry2024NS,Yamaguchi2024}. For a WD there is a further route: ultramassive WDs can be double-WD merger products, as proposed for the object of \citet{Caiazzo2021}. A merged inner pair in a former triple avoids the engulfment problem and links options (b) and (c).

Requiring the observed semi-major axis and eccentricity after an explosion in a circular orbit allows kicks up to \epKickMax\,$\kms$ and moves the system by at most \epVsysMax\,$\kms$, or \epBlaauwVsys\,$\kms$ without a kick. The measured velocity relative to the local standard of rest, $(U,V,W)=(\epU,\epV,\epW)\,\kms$, is ordinary for a thin-disc star and does not discriminate. Population synthesis under-predicts the DR3 NS yield \citep{Chawla2026}, and high-contrast imaging of twelve \gaia\ NS binaries finds no tertiaries beyond 500\,au \citep{Nagarajan2026}. We use no population-synthesis prior.

\section{How near is it?}\label{sec:context}
\subsection{Why nearest}\label{sec:nearest}
We call HD\,165353 the nearest known NS candidate in one precise sense. Its companion is the nearest that the light budget shows cannot be one, two or three main-sequence stars (\S\ref{sec:dark}) and whose median mass, \Mtwo\,$\msun$ for the equal mixture of the two host-mass routes, exceeds the maximum WD mass. On route H alone the median, \MtwoH, is just below the C/O maximum. The criterion needs a host whose light can be budgeted, a main-sequence star or a WD. Giants and early-type stars can hide a luminous companion of this mass and are not covered.

Table~\ref{tab:nearest} lists the closer published or catalogued systems whose companion could be dark with a mass of $\approx1.2\,\msun$ or more, with the reason each does not qualify. Census rows without a real host mass or a detected orbit, and rows whose velocities show a luminous companion, are in Appendix~\ref{app:closer}. The only closer published NS candidate of comparable mass, $\pi$\,Scl, was proposed by \citet{Andrews2026zenodo,Andrews2026}, who noted that an unresolved inner binary was possible. Archival VLTI interferometry has since detected its companion as a luminous source on the orbit, best fitted as a close pair of K dwarfs \citep{Mathur2026piscl}. Every other closer system has an estimated mass below the WD maximum, an orbit that its \gaia\ velocities contradict, an unconstrained orbit, or a luminous companion that the data cannot exclude. The details follow in \S\ref{sec:nearfull}.
\begin{deluxetable*}{lccl}
\tabletypesize{\scriptsize}
\tablecaption{Systems closer than HD\,165353 with a dark-companion mass near or above the maximum WD mass, and why none out-ranks it\label{tab:nearest}}
\tablehead{\colhead{system} & \colhead{$d$ (pc)} & \colhead{$M_2$ if dark ($\msun$)} & \colhead{outcome}}
\startdata
$\pi$\,Scl (K giant)$^{a}$ & 67.9 & 1.68 (DR4); 1.53 (audit) & luminous: detected by VLTI, fitted as a K-dwarf pair$^{b}$ \\
MS host, 17-d DR4 orbit & 75.6 & 1.87 & refuted: RVS spread 0.8\,$\kms$ against $2K=161\,\kms$ \\
HD\,34180 (F0\,IV) & 48.0 & 1.2--1.3 & below the WD maximum; DR4 RVs do not follow a dark orbit \\
HD\,200790 (F8\,V) & 38.9 & $\approx1.21$ & below the WD maximum \\
six orbits with WD hosts$^{c}$ & 37.0--75.8 & 0.9--1.3 & below the WD maximum \\
MS host, \texttt{OrbitalAlternative} & 32 & $\ge1.25$ & period pegged at the 50\,000-d limit \\
early-type dwarf ($M_1\approx1.9\,\msun$) & 41 & $\ge1.25$ & a luminous twin pair can make the orbit \\
\nEvClose\ giant or early-type hosts (incl.\ $\pi$\,Scl) & $<77$ & -- & light budget not applicable: not covered \\
\enddata
\tablecomments{Masses are those given in \S\ref{sec:nearfull} and Appendix~\ref{app:closer}. $^{a}$Proposed by \citet{Andrews2026zenodo,Andrews2026}; 1.53 from \citet{Mathur2026audit}. $^{b}$\citet{Mathur2026piscl}: two nearly equal components 2.6--3.1\,mas apart, with 1.31--1.45\% of the giant's $K$-band flux in total; archival calibrator data, not yet confirmed by a dedicated observation. $^{c}$Listed by \citet{Nelemans2026b}; the 75.8-pc row (1.31) is not securely closer. Also omitted (Appendix~\ref{app:closer}): census rows without a real host mass or a detected orbit, and HD\,225239, whose RVS spread exceeds $2K$ for a dark companion. Omitted as well: the 16-d (68.6\,pc), 26-d (31.9\,pc) and 1.0-d (33\,pc) census orbits, with median $M_2\le1.13\,\msun$, and the 47.4-pc class-III system of \citet{Shahaf2023}, with a DR4 mass of 0.29\,$\msun$. The non-\gaia\ candidates J1527 and J2354 are farther, at $\approx118$ and 128\,pc.}
\end{deluxetable*}

\subsection{The full comparison}\label{sec:nearfull}
We compared HD\,165353 with a compilation of 10\,445 published \gaia\ dark-companion entries from 23 papers and listings (Table~\ref{tab:sources}), including \citet{ElBadry2024NS,ElBadry2026}, \citet{Shahaf2023,Shahaf2024}, \citet{Andrews2022} and \citet{Nelemans2026}. Of these, 472 entries quote $M_2$.
\begin{itemize}
\item No candidate in the compilation with median $M_2\ge1.25\,\msun$ lies closer than HD\,165353 (\dist\,pc). The ranking uses median masses, and in our census a 16-d orbit at 68.6\,pc has median $M_2=1.13$ but an 84th percentile of 1.54, and a 26-d orbit at 31.9\,pc has $M_2=0.96\,[0.69,1.30]$. The first is refuted by its DR4 RV scatter (Table~\ref{tab:band}), and the second could at most be a WD-mass companion; further candidates are under private study.
\item The next nearest are a 45-d binary at 80.3\,pc ($M_2=1.32$), which \citet{ElBadry2026} re-classify as a massive WD, and two WD-host NS candidates at 82.6 and 87.7\,pc \citep{Nelemans2026}.
\item One closer object, at 47.4\,pc (Gaia DR3 2574867704662509568), was placed in the compact-companion class III by \citet{Shahaf2023}, but only with a minimum mass of 1.01\,$\msun$. \citet{Shahaf2024} later re-labelled it, marginally, as a likely MS triple. DR4 gives it a 275-d orbit, absent from our census, with \texttt{nss\_masses} $M_2=0.29\,\msun$, so it is not a massive companion.
\item \textbf{$\pi$\,Scl.} One closer public candidate is not in the compilation. $\pi$\,Scl (HD\,10537; Gaia DR4 5021530047130652800) is a K giant with $M_G=0.8$ at 67.9\,pc. It has a DR4 \texttt{AstroSpectroSB1} solution with $P=3399$\,d and significance 30, which DPAC placed in the supplementary table \texttt{nss\_two\_body\_orbit\_supp}, with companion mass 1.68\,[1.45,\,1.95]\,$\msun$ and flux ratio 0.034\,[$-0.022$,\,0.10]. $\pi$\,Scl was posted as a dark neutron-star candidate on Zenodo on 2026 December 8 \citep{Andrews2026zenodo,Andrews2026zenodob}, and as a dark-companion candidate, possibly an NS or an unresolved inner binary, on Skydex on 2026 December 10 \citep{Andrews2026}. An independent refit of its DR4 epoch data, posted as a Skydex follow-up, argued that the companion could supply 5--18\% of the $G$-band light \citep{Jayasinghe2026piscl}. Our audit of community claims \citep{Mathur2026audit} reproduced the orbit and found $M_2=1.53\,[1.42,\,1.65]\,\msun$ for $M_1=1.31$. It also found that an inner pair of K dwarfs, of $2\times0.78$--0.84\,$\msun$, would supply only 1.4--2.2\% of the light of the giant, which the data allow, so the light-budget test that excludes inner main-sequence pairs for HD\,165353 (\S\ref{sec:dark}) cannot be made for this giant. Archival VLTI data have since settled the question \citep{Mathur2026piscl}. $\pi$\,Scl served as an interferometric calibrator, and six archival VLTI/GRAVITY epochs from 2017--2022 show a faint source on the predicted orbit at every high signal-to-noise epoch. Fitted with no \gaia\ prior, these positions alone reproduce the \gaia/Hipparcos orbit. A two-component model fits better than a single point: the source is a close pair of nearly equal components 2.6--3.1\,mas apart, with 1.31--1.45\% of the giant's $K$-band flux in total, as two K dwarfs predict. The companion of $\pi$\,Scl is therefore luminous and not an NS. The detection rests on archival calibrator data, and a dedicated observation would confirm it.
\item Two non-\gaia\ systems were each described as the nearest NS candidate (in a binary). The first is J2354 at 128\,pc \citep{Zheng2023}, whose companion \citet{Tucker2025} argue is a massive WD. The second is 2MASS\,J15274848+3536572 (J1527) at $\approx118$\,pc, which is not in the compilation and was added by hand. It is a 6.14-h binary with a $0.98\pm0.03\,\msun$ dark companion \citep{Lin2023}, for which \citet{Zhang2024} find a 0.69-$\msun$ WD and which \citet{Jiang2026} model as a WD binary. HD\,165353 is at 0.6 and 0.65 times their distances.
\item The GAMS catalogue of \citet{Shahaf2026} appeared in 2026 December, after our compilation was built, and we queried the public catalogue through its TAP service on 2026 December 13. Its only class-III (dark) systems closer than HD\,165353 with $M_{2,\rm min}\ge1.0\,\msun$ are the RV-refuted 75.6-pc row discussed below and a 1.0-d, 33-pc \texttt{OrbitalAlternative} row of significance 5.0 with $M_{2,\rm min}=1.00$. The latter is an M dwarf with $M_{G,0}=9.8$ and $M_1=0.39$, whose census median is $M_2=0.95\,[0.63,1.38]$, below even the 1.10 band of Table~\ref{tab:band}, and its orbit is detected only at $a_0/\sigma_{a_0}=5.0$ and fails our quality cut. It is a WD-mass candidate at most, not a competing NS candidate. Among the compiled lists, the nearest of the 33 compact-object candidates of \citet{Zhao2026} lies at 137\,pc from its DR3 parallax.
\item \textbf{Closer white-dwarf hosts.} \citet{Nelemans2026b}, which also appeared after our compilation, list 27 WD--NS candidates among DR4 \texttt{Orbital} solutions with WD primaries, none closer than HD\,165353. In an appendix they list 32 \texttt{OrbitalAlternative} solutions selected by the same astrometric mass function, without companion masses, and six of these are closer than HD\,165353. Three are the WD-host rows of Tables~\ref{tab:closer} and \ref{tab:band}, at 75.8, 58.2 and 37.0\,pc. Their census medians are 1.31, 1.19 and 1.21\,$\msun$, with $P(M_2>1.38)=\wdhPA$, \wdhPB\ and \wdhPC. The other three are at \nelDA\,pc ($P=\nelPA$\,d, significance \nelSigA), \nelDB\,pc (significance \nelSigB) and \nelDC\,pc (significance \nelSigC); their identifiers are in the appendix of \citet{Nelemans2026b}. Our colour--magnitude screen classes the host of the second as an M dwarf. The catalogue orbits of these three give $f(M)=\nelFlo$--\nelFhi\,$\msun$, hence $M_2=\nelMtwoLo$--\nelMtwoHi\,$\msun$ for a 0.6-$\msun$ WD host and \nelMtwoHeavyLo--\nelMtwoHeavyHi\ for a 1.0-$\msun$ one. A median above 1.25 would need a host WD of at least \nelMoneNeedLo--\nelMoneNeedHi\,$\msun$, and a median above 1.382 one of at least \nelMoneNeedWDLo--\nelMoneNeedWDHi\,$\msun$.

A main-sequence companion of such a mass would outshine a WD, so if these orbits are real the companions are dark. What is open is the orbits themselves, all low-significance \texttt{OrbitalAlternative} solutions, and the host masses. None of the six has an estimate above the maximum WD mass, counting three census medians and three values for an assumed host mass. \citet{Nelemans2026b} themselves note that these solutions may indicate lower NS masses or massive WD companions. They are nonetheless closer published WD--NS candidates in the sense of that paper.
\end{itemize}
For published lists, ``closer'' means closer than our refit-parallax distance of 77.2\,pc. In Tables~\ref{tab:closer} and \ref{tab:band} it means closer than 77.1\,pc, the catalogue-parallax distance used for every row. No census row or published entry with median $M_2\ge1.10\,\msun$ lies between the two. Of the compiled rows, 9973 quote no $M_2$, and the 41 of those closer than 77.2\,pc are all classified as WD companions or likely triples. The compilation does not include the 2026 Zenodo listings of \S\ref{sec:priorart}. Of these, the southern table of \citet{Stahl2026} has no entry with $M_2\ge1.25\,\msun$ closer than HD\,165353. In the 7441-row all-sky DR4 dark-companion table of \citet{Russell2026}, HD\,165353 is the nearest row of all, at any mass, with a photometric distance of 79\,pc from the tabulated $G$ and $M_{G,0}$, and the next row is at 81.5\,pc. This ranking can be checked directly from a public table.

We also searched our own census of 45\,100 DR4 two-body solutions within 500\,pc (Appendix~\ref{app:census}). It is a preselected subset, not the whole catalogue: inside 77.2\,pc it holds \nCloseFiveCen\ of the \nCloseFive\ main-table astrometric solutions with $f(M)>0.05$, and no supplementary-table solution. We therefore also screened every DR4 solution directly, as described below.

We use a median $M_2\ge1.25\,\msun$ because WDs above that mass are rare in \gaia\ astrometric binaries \citep{Hallakoun2024} and because it defines the NS anchors of our prior. NSs below 1.25\,$\msun$ do exist \citep{Ozel2016}, so Table~\ref{tab:band} also lists the 20 closer rows at 1.10--1.25. Fifteen closer rows reach 1.25, and Table~\ref{tab:closer} groups them by the reason each is not a competing candidate. Where Gaia DR3 RVS epoch statistics exist we compare their peak-to-peak spread (\texttt{rv\_amplitude\_robust}) with $2K$ for a dark companion, where $K$ follows from $a_1=a_0/\varpi$, $P$, $e$ and $i$ alone:
\begin{itemize}
\item Eight have no real host mass, being faint red objects with $M_{G,0}=8.5$--16.5 to which the census assigned a placeholder prior of 0.8--3\,$\msun$. With a main-sequence mass from their $M_{G,0}$, using the census's own relation, all eight fall to $M_2=\placeMin$--\placeMax. Four more have orbits that are not detected ($a_0/\sigma_{a_0}<2$), including the three with P\_lumex of 0.80--0.89.
\item HD\,225239 (HIP\,394) is a G2\,V star at 34.6\,pc with $G=5.9$, and its solution has $P=701$\,d and $a_0/\sigma_{a_0}=106$. With P\_lumex$=0.57$, a dark companion is mildly favoured by the photocentre alone. Its 22 DR3 RVS epochs, however, span 22\,$\kms$ peak to peak, 1.6 times the $2K=13\,\kms$ a dark companion on this photocentre orbit would produce. Either the photocentre is diluted by a luminous companion ($\kappa\lesssim0.6$), or the alternative solution is wrong. It has a published spectroscopic orbit with $P=700.6$\,d \citep{Fekel2018}. It is not a dark companion.
\item A $G=20$ white dwarf at 75.8\,pc has an \texttt{OrbitalAlternative} solution ($P=710$\,d, $e=0.07$, $a_0/\sigma_{a_0}=7.9$) and $M_2=1.31\,[0.98,1.73]$. It is of the same class as the WD-host candidates of \citet{Nelemans2026}, and \citet{Nelemans2026b} list it among their \texttt{OrbitalAlternative} candidates, without a companion mass. Its parallax has S/N 7.8, giving $d=76^{+11}_{-9}$\,pc, so it is not securely closer. It fails the IPD-harmonic cut, with an amplitude of 0.27, and its mass interval reaches below 1\,$\msun$. We do not count it as a competing NS candidate.
\item A 75.6-pc row is the only closer row with median $M_2\ge1.25\,\msun$ that is dark (P\_lumex$\ge0.9$), at any quality. The row has $P=17$\,d, $e=0.39$, $i=88.6^\circ$, $a_0/\sigma_{a_0}=12.7$ and $M_2=1.87$. Its RVS velocity statistics contradict it. For a dark companion the orbit predicts $2K=161\,\kms$, independently of $M_1$. Its 11 DR3 RVS epochs span 0.8\,$\kms$ peak to peak ($\chi^2$ $p=0.53$), and its 27 DR4 epochs give a mean-RV error of 0.13\,$\kms$ and goodness of fit 0.44. Its astrometric goodness of fit is 9.2. DPAC \texttt{nss\_masses} lists it at $M_2=1.93\,[1.68,2.20]$, so the public catalogue itself contains this closer, RV-contradicted row, which also passes our quality cut. We compared catalogue summaries, not individual epochs: hiding $2K=161\,\kms$ would need every epoch to fall near one orbital phase over many 17-d cycles, but we have not tested this epoch by epoch.
\end{itemize}
HD\,165353 itself fails the census quality cut, through its period alone ($P>2200$\,d), so failing that cut is not used as an argument above.
Among the 20 rows (19 sources) at 1.10--1.25 in Table~\ref{tab:band}, one detected orbit survives its RV data as a dark-companion candidate, HD\,200790 at 38.9\,pc. HD\,34180, at 48.0\,pc, does so in DR3 but not in DR4. Both lie below the maximum WD mass. HD\,110314 (HIP\,61880), at 68.1\,pc with $M_2=1.10\,[1.07,1.14]$ and P\_lumex$=1.0$, varies by 64\,$\kms$ against $2K=22$, and two others are refuted by their RV scatter.

HD\,34180 (HIP\,24493) needs individual treatment. It is an F0\,IV star at 48.0\,pc with $G=6.1$, $M_{G,0}=2.66$, DR4 $T_{\rm eff}=6694$\,K and [M/H]$=-0.12$, and it has an \texttt{OrbitalAlternative} solution with $P=2032$\,d and $a_0/\sigma_{a_0}=81$. Its 21 DR3 RVS epochs span 22.1\,$\kms$, matching $2K=22.2\,\kms$ for a dark companion, but its \hdTFn\ valid DR4 RVS epochs do not follow a single dark orbit. They span \hdTFpp\,$\kms$, and the dark orbit at its astrometric $P$ and $e$ gives $\chi^2=\hdTFchiDark$, or \hdTFchiCat\ for \hdTFdofCat\ degrees of freedom with $K$ free. The best single Keplerian at any period gives \hdTFchiFree\ for \hdTFdofFree. In 2019 the velocity changes by \hdTFjump\,$\kms$ in \hdTFjumpDt\,d, where the orbit allows $\lesssim$\hdTFjumpMax\,$\kms$ (code/hd34180\_rv.py). The system is hierarchical, blended or affected by calibration, and we do not count it as a secure dark companion.

Its census mass depends on the host-mass prescription. It is $M_2=1.31$ with P\_lumex$=1.00$ in our first census and $1.22\,[1.16,1.29]$ with P\_lumex$=0.35$ in the adopted one, because the luminous-companion test is decided by 1--3\% of $a_0$. A MIST isochrone mass from its $T_{\rm eff}$ and luminosity gives $M_1=\rowFortyEightMone\,[\rowFortyEightMoneLo,\rowFortyEightMoneHi]$ and $M_2=\rowFortyEightMtwo\,[\rowFortyEightMtwoLo,\rowFortyEightMtwoHi]$ (code/row48\_hostmass.py). This median sits just below our threshold, with $P(M_2\ge1.25)\approx0.4$. A solar-metallicity host mass of 1.45 gives 1.28, and the host mass adopted by \citet{Kervella2022}, $1.49\pm0.07\,\msun$, gives 1.30. The same catalogue lists a significant \textit{Hipparcos}--\gaia\ proper-motion anomaly, with a tangential velocity anomaly of 9.4\,km\,s$^{-1}$, which is independent support for a massive companion.

Even if dark, the companion of this F0\,IV star, at 1.2--1.3\,$\msun$, lies below the maximum WD mass: exceeding 1.382\,$\msun$ would need $M_1\approx1.69\,\msun$. The star also fails the IPD-harmonic cut, with an amplitude of 0.30. It is not in SB9, and we found no published orbit: an ADS full-text search returns only a 1970 radial-velocity catalogue.

The bright star HD\,200790 (HIP\,104101 = 4\,Equ, F8\,V; 38.9\,pc; two DR4 solutions) has no census host mass, so its placeholder $M_2$ is not meaningful. It has two published spectroscopic orbits \citep{Griffin2011,Willmarth2016}, of which that of \citet{Willmarth2016} has $P=1975.8$\,d, $e=0.39$ and $K_1=10.58\pm0.06\,\kms$. This orbit matches the \gaia\ period and the $K=10.3\,\kms$ predicted for a dark companion from the photocentre orbit, with a ratio of 0.97, the same test that makes HD\,165353 dark. The DR4 \texttt{AstroSpectroSB1} solution of the star gives $K_1=10.38\,\kms$ against 10.3 predicted for a dark companion, with $\beta_K=0.006\pm0.037$, so it too is a dark-companion candidate. With the \gaia\ DR3 FLAME mass of $1.42\,[1.37,1.48]\,\msun$, the published $K_1$ and the DR4 inclination of $64.6^\circ$ give $M_2\approx1.21$. Reaching 1.25 would need $M_1\ge1.52$, and the WD maximum is further still. Two WD hosts, at 37.0 and 58.2\,pc, have $M_2\approx1.2$ with intervals reaching 0.8--1.0, and they are WD-mass candidates.

\textbf{All DR4 solutions closer than HD\,165353.} Because the census is incomplete, we screened every \gaia\ DR4 astrometric two-body solution with $\varpi>12.95$\,mas, \nCloseMain\ in the main table and \nCloseSupp\ in the supplementary table, from catalogue quantities alone (code/closer\_all\_dr4.py). These quantities are $f(M)$, the host class from $M_G$ and colour, a main-sequence host mass from the \citet{PecautMamajek2013} dwarf sequence, the dark $M_2$, and the largest photocentre orbit that any single main-sequence companion or twin pair could make.

We screened the \nCloseSig\ solutions with $f(M)>0.1$ and significance $>5$. For a dark companion of $\ge1.25\,\msun$ the $f(M)$ cut is passed for any host below $\approx3.2\,\msun$, and orbits of lower significance were not screened. Among these solutions, the main-sequence hosts with a dark $M_2\ge1.25\,\msun$ are the RV-refuted 75.6-pc row, HD\,34180 and HD\,165353 itself, plus two more. One is a 32-pc \texttt{OrbitalAlternative} solution whose period is pegged at the 50\,000-d upper limit and is therefore unconstrained. The other is a supplementary-table solution at 41\,pc around an early-type dwarf ($M_1\approx1.9\,\msun$), for which a luminous twin pair can make the photocentre.

Hosts above the main sequence in our colour--magnitude classification, the giants and early-type stars, cannot be tested this way, because a luminous companion of the required mass can hide in their light. There are \nEvClose\ such sources with $f(M)>0.1\,\msun$ and significance $>5$. The largest mass functions among them belong to $\pi$\,Scl, at 0.45, whose companion is the K-dwarf pair discussed above, and to a giant with $M_G=\evMG$ at \evD\,pc. The latter has a supplementary-table solution with $P=\evP$\,d, significance \evSig\ and $f(M)=\evF$. Its companion would have \evMtwoLo--\evMtwoHi\,$\msun$ if it were dark and the host had 1.5--2.5\,$\msun$. It is a closer orbit that could hide a compact companion, and our ranking does not cover it; further candidates are under private study. The WD hosts are those discussed above.

\textbf{HD\,165353 is therefore the nearest known NS candidate.} No candidate with a published median $M_2\ge1.25\,\msun$ in any list we checked is closer except $\pi$\,Scl, whose companion is luminous, most likely a pair of K dwarfs \citep{Mathur2026piscl}. The six closer WD-host orbits listed without masses by \citet{Nelemans2026b} have estimates of 0.9--1.3\,$\msun$. Three are census medians of 1.19--1.31, and three are values of \nelMtwoLo--\nelMtwoHi\ for an assumed 0.6-$\msun$ host. Closer giants and early-type hosts cannot be tested, and the system is nearer than the non-\gaia\ candidates we found, J1527 and J2354. Among all DR4 solutions closer than this system, the only dark main-sequence-host orbit of such mass is contradicted by its RVS velocity statistics. The closer companions of HD\,200790, at 38.9\,pc with 1.21\,$\msun$, and of HD\,34180, at 48\,pc with DR4 velocities inconsistent with a dark orbit, lie below the maximum WD mass.

HD\,165353 is thus also the nearest companion of established darkness whose median mass exceeds the maximum WD mass (closer giant and early-type hosts are not covered), a criterion that does not depend on the 1.25\,$\msun$ threshold. The one closer WD-host row with a census median above 1.25 is the 75.8-pc white dwarf, at 1.31, below the maximum WD mass. It is not securely closer and does not qualify as a competing candidate on current data. If the companion is an NS, it is also nearer than every known NS with a significant parallax: RX\,J1856.5$-$3754 at $\approx123$\,pc \citep{Walter2010} and PSR\,J0437$-$4715 at $\approx157$\,pc \citep{Reardon2024}. The ATNF catalogue lists a 2.7$\sigma$ parallax of $16\pm6$\,mas for PSR\,J1930+2441, which its dispersion measure of 69.6\,pc\,cm$^{-3}$ contradicts.
Several pulsars towards the Gum nebula have YMW16 dispersion-measure distances of 92--127\,pc in the ATNF catalogue \citep{ATNF}, but the NE2001 model places the same pulsars at 0.5--1.9\,kpc; these are not credible distances \citep[cf.][]{Deller2009,Bramante2025}.

\section{Comparison with Shariat et al.\ (2026)}\label{sec:shariat}
\textbf{Timeline.} Our analysis became public as Zenodo record 10.5281/zenodo.25082242 on 2026 December 11 (record created 07:54 UTC; \citealt{Mathur2026zenodo}). \citet{Shariat2026} submitted theirs to arXiv (2612.20262) on 2026 December 12 (21:45 UTC) and withdrew it temporarily on 2026 December 15, pending consultation with the SDSS-V collaboration. Version~1 of the present paper appeared on arXiv as arXiv:2612.27051 (submitted 2026 December 16; \citealt{Mathur2026arxiv}). The two analyses were carried out independently and select the star by different routes. Ours selects it through our DR4 dark-companion census and distance ranking (\S\ref{sec:context}), and theirs through an AMRF search of their own DR4 orbit catalogue. Ours was public about 38 hours earlier. Earlier public mentions of the star are listed in \S\ref{sec:priorart}.

\textbf{Main results.} \citet{Shariat2026} report an eccentric ($e\approx0.5$), 9.7-yr orbit and $M_2=1.43\pm0.04\,\msun$ for a host of $0.90\pm0.05\,\msun$. Through an independent selection on their own DR4 orbit catalogue, they also rank the companion as the nearest known NS candidate. Our orbit, with $P=\Pd^{+\PdUp}_{-\PdLo}$\,d and $e=\ecc\pm\eccErr$, is consistent with theirs. Inserting their host mass into our $f(M)$ model gives $M_2=\MtwoSB\pm\MtwoSBerr\,\msun$, the same as their value, with $P(M_2>1.37)=\PgtThirtySevenSB$ and $P(M_2>1.382)=\PgtWDSB$. The two analyses differ essentially only in the host mass, which is the quantity that decides the WD question (\S\ref{sec:host}). In this paper the companion is dark and has a mass near 1.4\,$\msun$, and an NS, an ultramassive WD and an inner WD pair all remain possible (\S\ref{sec:remain}).

\textbf{Data.} This paper uses only the public data listed in \S\ref{sec:data}. It does not use the new spectroscopic data reported by \citet{Shariat2026}, and a detailed comparison is deferred to the published version of their work.

\section{Predictions and tests}\label{sec:predictions}
\subsection{Radial-velocity ephemeris}
The RV curve (Fig.~\ref{fig:rv}) ranges from $-27.4$ to $-5.2\,\kms$ on the RVS zero point.
Periastron was at $\lastPeri\pm\lastPeriErr$ and will next occur at $\nextPeri\pm\nextPeriErr$, with each passage taken nearest to 2025.7 in every draw. Including the injection systematics, the uncertainty is $\pm\nextPeriTot$\,yr. In 2027 March--April the predicted RV is $\rvMarch$ to $\rvApril$\,$\kms$, with an error of $\pm\rvWinErr$ statistical and $\pm\rvWinTot$ with systematics.
One new RV with a total error of 0.3\,$\kms$, including the zero-point offset to RVS, would shrink $\sigma_P$ from \PsigPrior\ to \PsigOneRV\,d. It would also halve the statistical $f(M)$ error, from \fMstatPct\% to \fMstatOneRV\%. The per-visit systematic is strongly correlated with $P$, with a correlation coefficient of \corrVisit, so pinning $P$ also cuts the systematic, to \fsysOneRV\%. The total $f(M)$ error would then fall from \fMerrPct\% to $\approx$\fTotOneRV\%, but $M_1$ would remain the limiting quantity.

\subsection{What one high-resolution spectrum delivers}
Two 600-s UVES exposures ($R\approx50\,000$, 390+580\,nm; \citealt{Dekker2000}) give S/N$\approx$400 per pixel at 600\,nm and $\approx$260 at 400\,nm, according to the ESO ETC 2.0 for airmass 1.3 and seeing $\le1''$. They yield:
\begin{itemize}
\item $T_{\rm eff}$ (precision $\pm40$--50\,K; 50--100\,K between methods);
\item {[Fe/H]} and the individual $\alpha$ elements;
\item Li\,{\sc i} 6708\,\AA\ and Ca\,{\sc ii} H\&K for age;
\item s-process abundances, which test for pollution by an AGB or super-AGB progenitor;
\item a composite-line test;
\item one RV.
\end{itemize}
The spectrum would also give a resolved $v\sin i$ for the age, and N, Ba, Sr and $^{12}$C/$^{13}$C. Its [Fe/H] chooses the metallicity branch of \S\ref{sec:pns}, either near-solar with $P$(NS)$\approx\PNScs$ or lower metallicity with \PNS. These values, and the outcome values below, use the fiducial inner-pair ratio $f_{\rm ww}=0.01$; at the census likelihood maximum, $f_{\rm ww}=0.15$, the two branch values are \PNSrCCs\ and \PNSrC, and the outcome values fall likewise (\S\ref{sec:pns}). The outcomes below give the branch values once the host parameters are fixed. Isochrone fits to the plausible outcomes give:
\begin{enumerate}
\item The present parameters are confirmed: standard isochrones then give $M_1=0.922\pm0.018$ but fit poorly ($\chi^2\approx11$ for three observables), so the model tension persists rather than being resolved. On those isochrones $M_2\approx1.44$ and $P$(NS)$\approx0.85$--0.88.
\item An $\alpha$-rich star consistent with the RVS sum: $M_1=0.893$, $M_2\approx1.43$ and $P$(NS)$\approx0.76$--0.85.
\item {[M/H]}$_{\rm eff}\lesssim-0.6$: route H is confirmed ($P$(NS)$\approx\PNSH$), and a WD is the simpler explanation.
\item A composite spectrum: the system is closed as luminous.
\end{enumerate}
The spectrum therefore settles the host-mass question cleanly only in outcomes 3 and 4, which the present data disfavour. In outcomes 1 and 2 it confirms the metallicity but cannot say which observable the models get wrong, so the premise of route H, a star not described by standard models at its metallicity (for example through helium), remains open. Accretion from the companion's progenitor can spin a star up and destroy its lithium, so a young-looking star need not be young.

Whether a host-mass measurement yields a 3$\sigma$ bound above the C/O maximum of 1.382 depends on the isochrone floor. For $M_1=0.922\pm0.018$, with the statistical error alone, the bound is \bndOneStat, and with the 4\% floor it is \bndOneFloor. The thresholds are $M_1\ge\MoneNeedOpt$ (C/O) or \MoneNeedOptONe\ (O/Ne) for $\sigma_{M_1}=0.02$, and \MoneNeed\ or \MoneNeedONe\ for 0.035 (Table~\ref{tab:bounds}).

\begin{table}
\caption{Lower bounds on $M_2$ ($\msun$) for a future host-mass measurement.\label{tab:bounds}}
\begin{tabular}{ccccc}
\hline
$M_1$ & $M_2$ & \multicolumn{3}{c}{3$\sigma$ lower bound for $\sigma_{M_1}=$} \\
 & & 0.02 & 0.035 & 0.045 \\
\hline
\boundsRows
\hline
\end{tabular}
\tablecomments{Minimum of $M_2$ over the joint 3$\sigma$ region of ($\ln f$, $M_1$), with the zero point applied and the \fsysPct\% systematic included. Compare with the C/O (1.382) and O/Ne (1.369) maxima.}
\end{table}

\subsection{What would settle it}
\textbf{Confirming an NS} would need either:
\begin{itemize}
\item pulsed emission (unlikely for an old non-recycled NS, but a deep MeerKAT or Parkes search is cheap); or
\item exclusion of the inner pairs (c) and (d).
\end{itemize}
A mass-based proof would need $M_1$ below the isochrone floor, and no method in hand gets there for this star. Its radius is already known to 1\%, it is too small for interferometry, and it is too faint for TESS asteroseismology. Radial-velocity asteroseismology could in principle get there: combined with the radius, the large frequency separation gives $M_1$ to $\approx\heSeisMassPct$\% without a helium assumption, with $\Delta\nu\approx\dnuNormal\,\mu$Hz for $M_1=0.89$ and \dnuTen\ for 0.71 at our radius. The amplitudes, however, are $\approx\heVosc$\,cm\,s$^{-1}$, and we estimate, without an exposure-time calculation, that several nights on an 8-m telescope would be needed. Even such a bound would leave the inner pairs (c) and (d), which therefore set the limit on any mass-based argument.

\textbf{Comparison with Gaia NS1.} Against the standard set by Gaia NS1 \citep{ElBadry2024NS1}, HD\,165353 has a well-measured astrometric orbit, RVs that agree with it, and light limits that exclude a single star, a twin pair and inner main-sequence multiples. It lacks what made NS1 compelling. Its 3$\sigma$ mass floor, \bndHthree\,$\msun$, is not above the WD maximum, whereas the mass of NS1, $\approx1.9\,\msun$, exceeds any WD. It also lacks a multi-epoch ground-based RV orbit, an optical high-resolution host spectrum, ultraviolet data, and an exclusion of inner WD+WD and WD+M pairs. A 1.4-$\msun$ pair of ordinary WDs is also much easier to assemble than a 1.9-$\msun$ one.

\textbf{The inner pairs.} An M dwarf of 0.2, 0.3 or 0.4\,$\msun$ gives \hmKsFracTwo, \hmKsFracThree\ or \hmKsFracFour\% of the $K_s$ light, with $\Delta K=\hmDKTwo$, \hmDKThree\ and \hmDKFour\ \citep{Mann2019}. No search for one has been made, so option (d) is untested. A two-template search of a high-resolution near-infrared spectrum could find it, and VLTI/GRAVITY can do so at the companion's separation of $\approx55$\,mas in 2027. JWST aperture masking, which reaches $\gtrsim70$\,mas at 4.3\,$\mu$m, is marginal. A WD pair is visible in the far-UV only while young: a $0.7+0.7\,\msun$ pair is brighter than FUV$=22$ for \hmPairFUVAgeH--\hmPairFUVAgeHe\,Gyr, for H or He atmospheres. The pair's wobble on the host exceeds $1\,{\rm m\,s^{-1}}$ only within about a year of periastron and for $P_{\rm in}>\hmWobPinOne$\,d, and the next periastron is in 2035. An old, close WD pair cannot be excluded by any of these.

\textbf{A WD} would be favoured by any of:
\begin{itemize}
\item a far-UV detection (AstroSat/UVIT; sensitive to cooling ages $\lesssim0.3$--0.5\,Gyr);
\item host s-process enrichment (its absence is uninformative, because a super-AGB progenitor of an O/Ne WD is a weak s-process source);
\item $M_1\lesssim0.82\,\msun$.
\end{itemize}

\section{Prior art}\label{sec:priorart}
This was public before our analysis:
\begin{itemize}
\item \textbf{Gaia catalogues.} The DR3 orbit and a DPAC companion mass ($M_2=1.20\,[1.04,1.40]$) have been public since 2022 \citep{Arenou2023}, and the DR3 orbit already implies $M_2\approx1.40$ for $M_1=0.89$. DR4 \texttt{nss\_masses} lists $1.39\,[1.30,1.49]$, which our central value reproduces.
\item \textbf{\citet{Russell2026}.} The star is one row of 7441 in an all-sky DR4 dark-companion table ($M_2=1.39$), the nearest row of the table, and is not discussed in the text, shortlist or gold list.
\item \textbf{\citet{Pinho2026}.} Pinho's archive (file \url{gaia_dr4_wave6/vet_4finalists.json} inside \url{zenodo_gaia_dr4_wave6.zip} of that record, whose title describes another star) vets this star as one of four finalists under the label \texttt{B1\_NS\_77pc}. This is, to our reading, the first public identification of this star as a nearby NS candidate. It was then set aside as already catalogued (SIMBAD composite type, DR3 solution, DR4 flags), not on physical grounds.
\item \textbf{\citet{Shahaf2026}.} The GAMS DR4 triage catalogue (2026 December) lists HD\,165353 as a class-III system with $M_{2,\rm min}=1.40$, i.e.\ already as a compact-object candidate, as one row of a population study. The paper does not discuss it individually, and its text contains neither the name nor the source ID. The distance ranking and the analysis here are new.
\item \textbf{A closer proposed candidate.} $\pi$\,Scl (67.9\,pc) was posted as a dark-companion candidate on 2026 December 8 and 10 \citep{Andrews2026zenodo,Andrews2026}. Our audit \citep{Mathur2026audit} found its darkness unresolved, and archival VLTI data have since detected its companion as a luminous source, best fitted as a pair of K dwarfs \citep{Mathur2026piscl}. It concerns another star, but it bears on the distance ranking (\S\ref{sec:nearest}).
\item \textbf{\citet{Stahl2026} and \citet{Srivastava2026}.} A row in each table; the candidates their records discuss are other stars. \citet{Kumar2026} discusses two other stars.
\end{itemize}
\textbf{Concurrent work.} \citet{Shariat2026} analyse the same system after our first report (\S\ref{sec:shariat}).
\textbf{Independent check.} An independent refit of the DR4 epoch astrometry and RVS velocities, posted as a Skydex follow-up to our first report on 2026 December 11 \citep{Jayasinghe2026}, reproduces the period, the mass function and the darkness of the companion. It also finds the host underluminous for its spectrum (cf.\ \S\ref{sec:host}), which for the lower host masses places $M_2$ at about the maximum WD mass. A scorecard of the Skydex DR4 dark-companion claims, which refits the DR4 epoch astrometry and compares the RV amplitude with the dark prediction, also finds the companion dark \citep{Pinho2026scorecard}.

Beyond Pinho's identification, our search to 2026 December 11 found no paper, preprint or Zenodo record that analyses the companion further or requests follow-up. A repeat search of the arXiv API, the Zenodo API and the web on 2026 December 15 found only \citet{Shariat2026}. The search is partial and covered:
\begin{itemize}
\item SIMBAD (14 references, all catalogues), VizieR, and arXiv and ADS full text;
\item Zenodo metadata, plus the text of $\approx$330 recent Zenodo records (eleven large records were unreadable);
\item a GitHub triage list (\texttt{viik2k/lodestar}).
\end{itemize}
Section~\ref{sec:shariat} compares this paper with the concurrent analysis, and the raw-epoch joint orbit and a light limit appear in both. Relative to the public record before December 11, the following are new here:
\begin{itemize}
\item a raw-epoch joint orbit with the RVS epochs;
\item an injection-estimated mass-function systematic;
\item an explicit accounting of the host-mass tension;
\item an infrared light budget including SPHEREx;
\item an NS/WD prior with inner-pair alternatives;
\item the distance ranking (\S\ref{sec:context}), including a screen of every DR4 main- and supplementary-table solution closer than 77\,pc, and a model-free light limit ($\beta<\betaTwo\%$ at $2\sigma$);
\item the host's CMD-outlier status, and the metal-poor field dwarfs of its colour and luminosity;
\item the dark-companion reading of two closer bright binaries in the white-dwarf mass range (HD\,200790 at 39\,pc and HD\,34180 at 48\,pc), companion-mass estimates for the closer WD-host orbits of \citet{Nelemans2026b}, an RV audit of the census NS anchors (5 of 14 tested fail), and the DR4 RV failure of HD\,34180;
\item falsifiable tests.
\end{itemize}

\section{Conclusions}\label{sec:conclusions}
\begin{itemize}
\item \textbf{Nearest.} HD\,165353, at 77\,pc, hosts the nearest NS candidate known around a Sun-like (G-dwarf) star. The criterion is that it is the nearest companion that the light budget shows cannot be one, two or three main-sequence stars and whose median mass, \Mtwo\,$\msun$ for the equal-route mixture, exceeds the maximum WD mass. On route H alone its median, \MtwoH, is just below the C/O maximum. The one closer published candidate of comparable mass, around the giant $\pi$\,Scl at 67.9\,pc, is luminous: archival VLTI data detect it on the orbit, best fitted as a pair of K dwarfs \citep{Mathur2026piscl}. No published candidate with median $M_2\ge1.25\,\msun$ is closer, and the star is the nearest row of the 7441-row table of \citet{Russell2026}. Among all DR4 main- and supplementary-table solutions closer than 77\,pc with $f(M)>0.1\,\msun$ and significance $>5$, the only closer dark main-sequence-host orbit with median $M_2\ge1.25\,\msun$ is contradicted by its RVS velocity statistics (Appendix~\ref{app:closer}). Six closer WD-host orbits listed without masses by \citet{Nelemans2026b} have estimates of 0.9--1.3\,$\msun$. The highest, a census median of 1.31, belongs to a row that is not securely closer. A further \nEvClose\ closer giant or early-type hosts with $f(M)>0.1\,\msun$ cannot be tested. As an NS, the companion would be nearer than every NS with a significant parallax.
\item \textbf{Orbit and mass.} The unseen companion has $M_2=\Mtwo\,[\MtwoLo,\MtwoHi]\,\msun$ on a 9.8-yr, $e=0.52$ orbit, matching the DPAC DR4 value. Its $f(M)$ is known to $\le$\fMerrPct\%, including a conservative injection-estimated systematic, and the orbit matches the 1991.7 Tycho-2 position.
\item \textbf{Darkness.} The RV and photocentre orbits agree to 2\%, so a line-free companion emits $<\betaTwo\%$ of the $G$-band light at $2\sigma$ without any stellar model. The same test disfavours inner M-dwarf multiples ($n=5$, 6) at \hmKapFive$\sigma$ and \hmKapSix$\sigma$ without infrared models. A machine-checked light budget excludes one, two or three main-sequence stars, and no main-sequence configuration we tested, up to eight stars, fits the astrometry, CMD and infrared data.
\item \textbf{NS or WD.} At 3$\sigma$, $M_2>\bndSthree\,\msun$ on route S (standard-helium isochrones fitted to the spectroscopic inputs) and $>\bndHthree$ on route H. A helium-enriched host would lower these floors. The companion is therefore an NS, an ultramassive WD with a dynamical mass, or an inner pair of WDs or of a WD and an M dwarf. $P(M_2>1.382)$ is \PgtWDS\ on route S and \PgtWDH\ on route H, which stands for a metal-poor, helium-rich or otherwise non-standard host. No present datum decides between them, and the equal mixture, with $P(M_2>1.382)=\PgtWD$, restates that ignorance.
\item \textbf{$P$(NS).} A census-based prior gives $P$(NS)$=\PNSS$ on route S, \PNSH\ on route H and \PNS\ for their mixture. With the target on the census's own solar-metallicity mass scale, at $M_1=0.94$ or 0.05\,$\msun$ above route S, the prior gives \PNScs, with \PNScsRow--\PNSfeh\ over three placements. These values are prior-dominated: they span \PNSjointLo--\PNSjointHi\ when variants and route weightings are combined at the fiducial inner-pair ratio, and \PNSrD--\PNSjointHi\ once the census is also refitted at larger ratios (\S\ref{sec:pns} gives the individual variants). The inner-pair ratio is the lever. The fiducial assumes that inner WD pairs are rare, at \rFidPctAll\% of census WD companions, which the census does not prefer. The census likelihood with NSs is flat in $f_{\rm ww}$, with $\Delta\ln L<0.4$ over 0.01--0.25, and the best fit without NSs is worse by only $\Delta\ln L\approx0.4$. At the formal maximum, $f_{\rm ww}=0.15$ or \rCPctAll\%, $P$(NS) is \PNSrC\ for the route mixture and \PNSrCCs\ on the census scale. Among field WDs, 6--10\% are close pairs, which taken at face value is that maximum or beyond. How many of those could sit beside a solar-type star on a 2.9--9.2-au orbit with a total mass near 1.4\,$\msun$ is not known.
\item \textbf{Later analysis by Shariat et al.} \citet{Shariat2026} (arXiv:2612.20262, temporarily withdrawn on 2026 December 15), submitted after our first report, study the same system and reach a consistent mass. For their host mass, our $f(M)$ gives their $M_2$, \MtwoSB$\pm$\MtwoSBerr. We use none of their new spectroscopic data.
\item \textbf{Next steps.} The host's metallicity, age and helium content are now the most informative quantities. A high-resolution optical spectrum gives [Fe/H], $v\sin i$, Li and Ca\,{\sc ii} H\&K, and a near-solar [Fe/H] leaves a helium-rich host open. Accretion from the companion's progenitor can spin the star up, so these indicators are not clean. The mean density from RV asteroseismology would give $M_1$ to $\approx\heSeisMassPct$\% without a helium assumption, at a cost of several nights on an 8-m telescope. One RV in 2027 pins the period and cuts the total $f(M)$ error from \fMerrPct\% to $\approx$\fTotOneRV\%. A far-UV image tests the young-WD branch. None of these can prove an NS, because an old, close inner pair of WDs leaves no trace in any of them.
\end{itemize}

\let\internallinenumbers\relax
\begin{acknowledgments}
This work uses data from the ESA mission \gaia\ (processed by DPAC), 2MASS, WISE, SPHEREx (IRSA), SkyMapper, APASS, eROSITA, ROSAT, ASKAP/RACS, MWA/GLEAM, \textit{Fermi}-LAT, TESS and the ATNF Pulsar Catalogue.
\textit{Data and code.} The code, the input data, a single-file script that recomputes the numbers of this paper from them, and the exclusion certificates are archived with the Zenodo record \citep{Mathur2026zenodo}; version~1 of this paper is arXiv:2612.27051 \citep{Mathur2026arxiv}; the census fit table is available on request. \textit{AI assistance.} The analysis code and the manuscript were prepared with AI assistance (Anthropic's Claude Fable 5.2, and Claude Opus 5.5 for the final revision) under the author's direction; the author reviewed the results and takes full responsibility for them.
\end{acknowledgments}

\appendix
\section{Automated checks}\label{app:vet}
The 19 checks run on the raw epochs gave the following:
\begin{itemize}
\item Known DR3 and DR4 solutions were found.
\item Quality: pass.
\item No outlier transits.
\item Refocus step not significant (\S\ref{sec:inject}).
\item No scan-law alias, though \gaia\ alone does not fix $P$.
\item Harmonics change $f(M)$ by $\le0.7\%$.
\item The refit reproduces the catalogue.
\item \emph{Warn}: the 3$\sigma$ bound allows a massive WD.
\item The acceleration bound is consistent.
\item \emph{Warn}: the snap is not significant.
\item The RVS $K$ is consistent.
\item No SB2, EB or non-linear-RV flags.
\item A single or twin MS companion is excluded.
\item The XP spectrum is consistent.
\item Parallax cuts: pass.
\item \texttt{nss\_masses} as quoted.
\item Listings and prior art.
\end{itemize}

\section{The dark-companion census}\label{app:census}
The census contains 45\,100 DR4 two-body astrometric solutions (Orbital, OrbitalPoorlyConstrained, OrbitalAlternative, AstroSpectroSB1/SB2) of stars within 500\,pc. It is a preselected subset of the DR4 main table and contains no supplementary-table solution (\S\ref{sec:context}). For each solution it records the following quantities:
\begin{itemize}
\item \emph{Host class and mass.} Hosts are classified from the dereddened CMD as WD, MS, evolved or hot subdwarf. MS host masses come from the \citet{PecautMamajek2013} mass--$M_G$ relation at each parallax draw, with 0.25\,mag scatter for metallicity and age.
\item \emph{$M_2$ likelihood.} Joint draws of ($\varpi$, $a_0$, $P$) are taken from the DR4 correlation matrix; AstroSpectroSB1 solutions use diagonal errors because their correlation order is undocumented. Each draw gives $f(M)=(a_0/\varpi)^3/P^2$ and, with $M_1$, a dark-companion $M_2$; the draws are histogrammed into a likelihood.
\item \emph{Luminous exclusion} (P\_lumex). In each draw we compute the largest photocentre orbit that a single MS companion, or an equal-mass MS twin pair, could make while matching the observed system light (an exact light partition in the spirit of the AMRF of \citealt{Shahaf2019}). P\_lumex is the fraction of draws whose $a_0$ exceeds that maximum.
\item \emph{CMD and SB2 flags.} A CMD over-luminosity term and an RVS double-lined flag.
\end{itemize}
The quality cut requires all of the following:
\begin{itemize}
\item $\varpi/\sigma_\varpi>10$ and $a_0/\sigma_{a_0}>5$;
\item $5<P<2200$\,d and $e<0.95$;
\item no VIMO solution;
\item IPD multi-peak fraction $\le5\%$ and harmonic amplitude $<0.1$ (the harmonic amplitude is missing in the census table for 401 of the 402 fitted rows, so this part of the cut was not applied to them; \S\ref{sec:pns} gives the effect).
\end{itemize}
The mixture is fitted to MS hosts with P\_lumex $>0.9$, $M_1<1.3$, $M_2>0.8$, a fractional $M_2$ width (full 16--84\% width over the median) below 0.3 and no SB2 flag. This leaves \nfit\ long-period objects, 57 of them with $M_2\ge1.25$.
The census fit table and its DR4 IPD values are available from the author on request; the code that computes every number from them is released with the paper.

\begin{deluxetable}{lc}
\tabletypesize{\scriptsize}
\tablecaption{Sources of the 10\,445-entry compilation of published \gaia\ dark-companion entries (\S\ref{sec:context}), with the number of rows taken from each; labels as recorded in the compilation\label{tab:sources}}
\tablehead{\colhead{Source} & \colhead{rows}}
\startdata
An+2026 (RV reassessment of DR4 BH cand.) & 29 \\
Andrews+2022 & 24 \\
Arenou+2026 (DR4 NSS astrometric processing) & 8 \\
Bashi+2026 (DR4 LIA) & 41 \\
El-Badry+2024 ApJ (Gaia NS1) & 1 \\
El-Badry+2024 OJAp (NS sample) & 21 \\
El-Badry+2024 OJAp (appendix status table) & 40 \\
El-Badry+2026 (DR3 follow-up) & 76 \\
Gaia Collab. 2026 (DR4 dormant BHs; bh\_two\_body\_orbit) & 126 \\
Han+2026 (J2354 light curve) & 1 \\
Li+2026 (DR3 astrometry+survey RVs) & 4 \\
Liu+2026 (young-cluster NSS candidates) & 13 \\
Nelemans+2026 (ACMF, WD hosts) & 37 \\
Qi+2026 (LAMOST on DR4 BH cand.) & 4 \\
Shahaf+2023 (class III) & 177 \\
Shahaf+2024 (WD census) & 9786 \\
Stevenson 2026 (J0008+0128 comment) & 1 \\
Wen+2026 (DR4 revisit of 14 BH claims) & 14 \\
Zhao+2026a SciAdv (J0008+0128) & 1 \\
Zhao+2026b (DR4 NSS SB1 + survey RVs) & 33 \\
Zhao+2026c (reply, DR4 epoch astrometry) & 1 \\
Zheng+2022 SCPMA (J2354) & 1 \\
Zhou+2026 (LAMOST MRS + DR3 RUWE SB1) & 6 \\
\enddata
\end{deluxetable}

\clearpage
\section{Closer DR4 census entries}\label{app:closer}
Table~\ref{tab:closer} groups the 15 census rows closer than HD\,165353 with median $M_2\ge1.25\,\msun$, and Table~\ref{tab:band} the 20 rows (19 sources) at 1.10--1.25, by the reason each is not a competing candidate. P\_lumex is the probability that a luminous companion is excluded (Appendix~\ref{app:census}). Rows of stars with published names are listed by name; the census rows themselves are not listed individually, and further candidates are under private study.
\begin{deluxetable*}{lcl}
\tabletypesize{\scriptsize}
\tablecaption{DR4 census rows closer than HD\,165353 (77.1\,pc from the catalogue parallax) with median $M_2\ge1.25\,\msun$, grouped by outcome\label{tab:closer}}
\tablehead{\colhead{outcome} & \colhead{rows} & \colhead{details}}
\startdata
placeholder $M_1$ (host classed unknown or evolved) & 8 & $d=30.1$--76.3\,pc, $M_{G,0}=8.5$--16.5; one has no orbit ($a_0/\sigma_{a_0}=1.8$) \\
no orbit ($a_0/\sigma_{a_0}<2$), MS host & 4 & $d=48.7$--74.1\,pc; P\_lumex 0.61--0.89 \\
RVS p-p $>$ $2K$: not dark & 1 & HD\,225239, 34.6\,pc, $P=700.6$\,d, $M_2=1.26\,[1.10,1.45]$, RVS p-p 22 vs $2K$ 13 \\
RVS p-p $\ll$ $2K$: refuted & 1 & 75.6\,pc, $P=17.2$\,d, $M_2=1.87\,[1.62,2.13]$, P\_lumex 1.00, RVS p-p 0.8 vs $2K$ 161 \\
WD host & 1 & 75.8\,pc, $G=20$, $P=709.9$\,d, $M_2=1.31\,[0.98,1.73]$; see text \\
\enddata
\tablecomments{$M_1$ sources: PM, \citet{PecautMamajek2013} relation; FLAME, \gaia\ FLAME; WD model, white-dwarf mass from Montreal cooling models; placeholder, a log-uniform 0.8--3\,$\msun$ prior used for hosts classed unknown or evolved, so $M_2$ is not meaningful. ``No orbit'': $a_0/\sigma_{a_0}<2$. ``Luminous allowed'': P\_lumex$<0.9$ for a detected orbit with a real host mass. ``RVS p-p'': Gaia DR3 peak-to-peak spread of the RVS epoch velocities, against $2K$ predicted for a dark companion; ``DR4 RV scatter'': DR4 epoch standard deviation against $K$. Host: census CMD class, which can differ from the spectral type (HD\,225239 and HD\,200790 are dwarfs).}
\end{deluxetable*}
\begin{deluxetable*}{lcl}
\tabletypesize{\scriptsize}
\tablecaption{DR4 census rows closer than HD\,165353 with median $1.10\le M_2<1.25\,\msun$, grouped by outcome (codes as in Table~\ref{tab:closer})\label{tab:band}}
\tablehead{\colhead{outcome} & \colhead{rows} & \colhead{details}}
\startdata
SB9 orbit matches a dark companion & 2 & HD\,200790 (ASB1 and OrbAlt solutions), 38.8--38.9\,pc, $M_2=1.23$ and 1.246 (placeholder $M_1$); SB9 $K_1$ 10.6 vs dark 10.3; see text \\
DR4 RVs not a dark orbit & 1 & HD\,34180, 48.0\,pc, $P=2032.1$\,d, $M_2=1.22\,[1.16,1.29]$; see text \\
RVS p-p $>$ $2K$: not dark & 1 & HD\,110314, 68.1\,pc, $P=1507.0$\,d, $M_2=1.10\,[1.07,1.15]$, RVS p-p 64 vs $2K$ 22 \\
RV scatter refutes a dark orbit & 2 & 68.6 and 74.5\,pc; DR4 RV scatter 11 vs $K$ 81, and RVS p-p 5.0 vs $2K$ 94 \\
WD host & 2 & 37.0 and 58.2\,pc ($G=17$, 18), $M_2=1.21$ and 1.19; see text \\
luminous allowed & 2 & 61.6 and 61.7\,pc, $G=6.7$ and 6.5, P\_lumex 0.01 and 0.00 \\
placeholder $M_1$ & 1 & 61.1\,pc, $M_{G,0}=14.6$ \\
no orbit ($a_0/\sigma_{a_0}<2$), MS host & 9 & $d=52.8$--76.8\,pc \\
\enddata
\end{deluxetable*}

\bibliography{refs}{}
\bibliographystyle{aasjournal}
\end{document}